%% file: main.tex
\pdfoutput=1
\documentclass[letterpaper,twocolumn,10pt]{article}

\usepackage{usenix-2020-09}
\usepackage[compact]{titlesec}

\usepackage{tikz}
\usetikzlibrary{arrows.meta,positioning,shapes.geometric,fit,calc}
\usepackage{tabularx}
\usepackage{subcaption}
\usepackage{caption}
\usepackage{algorithm}
\usepackage[noend]{algpseudocode}
\usepackage{xspace}
\usepackage{times}
\usepackage{latexsym}
\usepackage[export]{adjustbox}
\usepackage{hyperref}
\usepackage{multirow}
\usepackage{array}
\usepackage{comment}
\usepackage{url}
\usepackage{xurl}
\usepackage[normalem]{ulem}
\usepackage{mdwlist}
\usepackage{amsmath}
\usepackage{amsfonts}
\usepackage{amsthm}
\usepackage{booktabs}
\usepackage{centernot}
\usepackage{fancyvrb}
\usepackage{listings}
\usepackage{alltt}
\usepackage[ampersand]{easylist}
\usepackage{fancybox}
\usepackage{graphicx}
\usepackage{tcolorbox}
\usepackage{xcolor}
\usepackage{cite}
\usepackage{verbatim}
\usepackage{mathtools}
\usepackage[framemethod=tikz]{mdframed}
\usepackage{enumitem}
\usepackage{arydshln}

\usepackage{makecell}
\usepackage{threeparttable}
\usepackage{placeins}
\usepackage{float}
\usepackage{needspace}
\usepackage{framed}
\usepackage{etoolbox} %

\hypersetup{pdfstartview=FitH,pdfpagelayout=SinglePage}
\newcolumntype{C}[1]{>{\centering\arraybackslash}m{#1}}
\newcolumntype{R}[1]{>{\raggedleft\arraybackslash}m{#1}}
\newcolumntype{L}[1]{>{\raggedright\arraybackslash}m{#1}}

\newtcolorbox[auto counter]{policybox}[2][]{
    colback=gray!4,
    colframe=black!65,
    boxrule=0.6pt,
    arc=1.5pt,
    left=4pt,
    right=4pt,
    top=4pt,
    bottom=4pt,
    title=\textbf{Box~\thetcbcounter: #2},
    #1
}

\definecolor{reqboxblue}{RGB}{28,35,105}
\definecolor{reqboxbg}{RGB}{248,248,255}
\newtcolorbox{requirementbox}{
    colback=reqboxbg,
    colframe=reqboxblue,
    boxrule=0.8pt,
    arc=1.2mm,
    left=4pt,
    right=4pt,
    top=3pt,
    bottom=3pt,
    before skip=0.6em,
    after skip=0.7em
}

\definecolor{codeblue}{rgb}{0,0,1}
\definecolor{codegreen}{rgb}{0,0.6,0}
\definecolor{codegray}{rgb}{0.5,0.5,0.5}
\definecolor{codepurple}{rgb}{0.58,0,0.82}
\definecolor{backcolour}{rgb}{0.95,0.95,0.92}
\definecolor{nocolor}{rgb}{1,1,1}

\definecolor{red}{rgb}{0.6,0,0}
\definecolor{blue}{rgb}{0,0,0.6}
\definecolor{green}{rgb}{0,0.8,0}
\definecolor{cyan}{rgb}{0.0,0.6,0.6}
\definecolor{lightgray}{gray}{0.98}
\definecolor{lightblue}{rgb}{0.13,0.67,0.8}
\definecolor{lightorange}{RGB}{255,247,230}
\definecolor{keywordcolor}{RGB}{94,20,64}
\definecolor{bluekeywords}{rgb}{0,0,1}
\definecolor{greencomments}{rgb}{0,0.5,0}
\definecolor{redstrings}{rgb}{0.64,0.08,0.08}
\definecolor{xmlcomments}{rgb}{0.5,0.5,0.5}
\definecolor{types}{rgb}{0.17,0.57,0.68}
\definecolor{KWColor}{RGB}{0,0,255}
\definecolor{AnnotationColor}{RGB}{0,137,180}
\definecolor{BlackColor}{RGB}{0,0,0}
\definecolor{CommentColor}{rgb}{0.12,0.38,0.18}
\definecolor{StringColor}{rgb}{0.06,0.10,0.98}
\definecolor{darkred}{rgb}{0.65,0,0}
\definecolor{lightgrey}{rgb}{0.8,0.8,0.8}
\definecolor{marmalade}{RGB}{193,101,18}
\definecolor{peach}{RGB}{250,217,193}
\definecolor{lime}{RGB}{220,237,193}

\lstdefinestyle{model-spec}{
  showspaces=false,
  showtabs=false,
  tabsize=2,
  columns=flexible,
  keepspaces=true,
  language={Java},
  numbers=left,
  xleftmargin=1.2em,
  basicstyle=\ttfamily\footnotesize,
  commentstyle=\color{CommentColor}\ttfamily\footnotesize,
  stringstyle=\color{CommentColor},
  escapeinside={/*@}{@*/},
  numberstyle=\scriptsize\color{gray},
  showstringspaces=false,
  upquote=true,
  framexleftmargin=1.5em,
  keywords={channels, params, signals, loop, Input, Inference},
  keywords=[2]{ms, px, kbps, s},
  keywords=[3]{default},
  keywordstyle=\color{BlackColor}\bfseries,
  keywordstyle=[2]\color{codeblue},
  keywordstyle=[3]\color{red},
  moredelim=[il][\color{darkgray}]{$$},
}

\mdfdefinestyle{background}{
  backgroundcolor=lightorange,
  innerrightmargin=0cm,
  innertopmargin=-0.1cm,
  innerbottommargin=-0.10cm,
  leftmargin=0cm,
  roundcorner=2pt
}

\mdfdefinestyle{tracebox}{
  backgroundcolor=lightorange,
  linecolor=black,
  linewidth=0.4pt,
  roundcorner=2pt,
  innertopmargin=0.55em,
  innerbottommargin=0.55em,
  innerleftmargin=0.8em,
  innerrightmargin=1.5em,
  skipabove=0pt,
  skipbelow=0pt
}

\usepackage[textsize=tiny,textwidth=0.6in]{todonotes}
\newcommand{\sys}{\textsc{Cadence}\xspace}

\AtBeginDocument{%
}

\newcounter{defn}[section]
\renewcommand{\thedefn}{\arabic{section}.\arabic{defn}}

{}
{}

{}

{}

\title{Cadence: Rethinking Real-Time Communication for Full-Duplex Omni-Model Interaction}
\author{%
{\rm Ziqian Liu$^{1}$\hspace{1.2em}Minghao Li$^{1}$\hspace{1.2em}Zhaoyi Li$^{1}$\hspace{1.2em}Haiping Wang$^{2}$\hspace{1.2em}Hebin Yu$^{2}$\hspace{1.2em}Yiming Qiu$^{1}$} \\[0.4em]
$^{1}$The University of Hong Kong \qquad $^{2}$Independent Researcher%
}

\begin{document}

\maketitle

\input{tex/0-abstract}

\input{tex/1-intro}

\input{tex/2-background}

\input{tex/3-overview}

\input{tex/4-design-3}

\input{tex/5-implementation}

\input{tex/6-evaluation}

\input{tex/7-discussion}

\input{tex/8-relatedwork}

\input{tex/9-conclusion}

\newpage\clearpage
\bibliographystyle{abbrv}
\begin{small}
\bibliography{paper}
\end{small}

\end{document}

%% file: tex/0-abstract.tex
\begin{abstract}

 Full-duplex omni models are transforming human--AI interaction from turn-based exchanges into continuous real-time conversations. Rather than viewing the model as a replacement for a human endpoint, we argue for a new perspective:  the model is a stateful computational middlebox inside a human-centered feedback loop, tightly coupling network transport, model serving, and user playback across the end-to-end interaction. We present \sys, an AI-native real-time communication stack that enables cross-stage coordination with lightweight signals. \sys combines model-aware uplink adaptation, network-aware model inference scheduling, and generation-aware downlink delivery and playback control. Across diverse network and serving conditions, \sys reduces playback deadline misses by up to 49.0\% and improves model accuracy by up to 57.1\%, while maintaining low response latency, demonstrating the promise of cross-stage coordination for AI-native real-time communication.

\end{abstract}

%% file: tex/1-intro.tex
\section{Introduction}

Large language models are rapidly moving beyond turn-based question answering toward real-time, full-duplex multimodal interaction~\cite{doubao2026,microsoft_copilot_vision_2025,soulfun_ai_2026,duolingo_max_2026,glm_realtime,grok2026}. Instead of submitting a complete query and waiting for a response, users can speak while sharing their camera or screen, interrupt the model mid-sentence, point to new visual evidence, and continuously refine their intent as the interaction unfolds. A growing landscape of systems, including Gemini Live~\cite{google_gemini_live}, Qwen-3.5-Omni-Realtime~\cite{team2026qwen3}, and GPT-Live~\cite{openai2026gptlive}, is beginning to support this experience. Their capabilities enable applications ranging from visual assistance~\cite{doubao2026,chatgpt2026,inmo2026} and real-time translation~\cite{translation1,translation2,translation3} to meeting agents~\cite{meeting1,meeting2}, interactive avatars~\cite{avatar1,avatar2,avatar3}, and embodied AI~\cite{embodied1,embodied2}. More fundamentally, they turn model interaction into a continuous real-time process in which perception, reasoning, generation, and user feedback overlap in time~\cite{yao2026joyai,openai2026gptlive}.

\begin{figure}[t]
  \centering
  \includegraphics[width=0.48\textwidth]{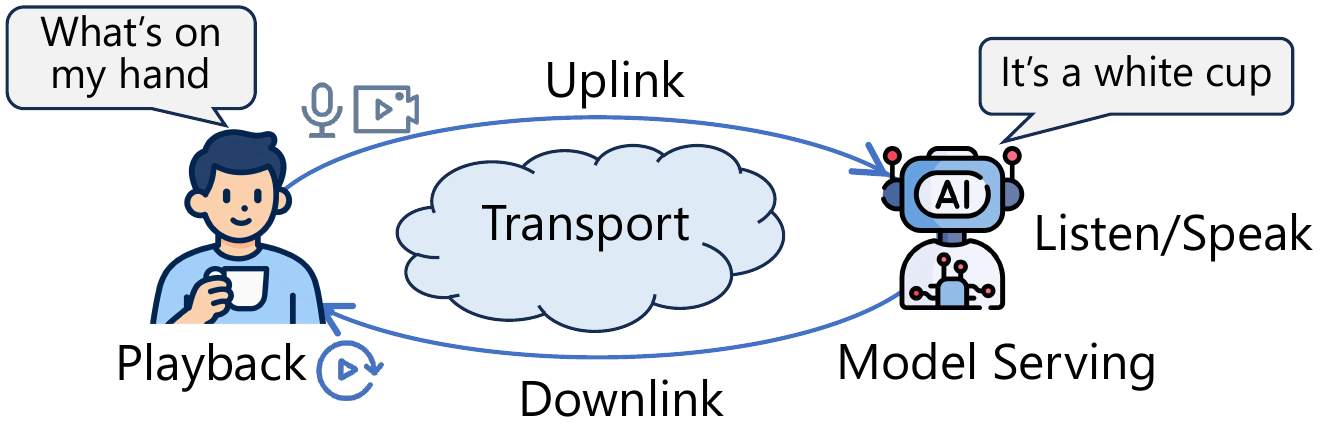}
  \caption{Full-duplex omni-model interaction.}
  \label{fig:intro2}
\end{figure}

In conventional real-time communication ~\cite{webrtc,websocket,webtransport},  
each endpoint symmetrically acts as both sender and receiver, 
generating information for the other to consume along a shared real-world timeline.  
Full-duplex AI communication, in contrast, calls for a fundamentally different perspective. 
As Figure~\ref{fig:intro2} shows, the human user is the sole interaction endpoint that serves as both sender and receiver, 
while uplink transport carries human-generated input into model serving, 
and downlink transport and playback deliver model-generated output back to the user.
Together, these system components form the latency-sensitive path that determines user quality of experience (QoE). 
The model is thus best viewed as a \emph{stateful computational middlebox inside a human-centered feedback loop}, 
rather than a substitute for a human endpoint.

Such a closed-loop structure breaks the traditional boundaries among network transport, model serving, and user playback. 
These stages were designed around different local objectives: 
transport delivers media efficiently, model serving manages inference latency and throughput, 
and playback absorbs jitter for a smooth experience. 
In full-duplex interaction, however, \textit{the state that determines the right decision at one stage often resides in another}. 
Uplink transport determines when input becomes available to the model and at what quality; 
model serving determines when output becomes available to the downlink; 
and playback determines how urgently further model output is needed. 
Full-duplex AI therefore shifts the design focus from optimizing individual stages to jointly optimizing their interactions across the end-to-end path.

At first glance, enabling cross-stage coordination appears straightforward: each stage could simply expose its local state to the others and optimize toward a common end-to-end objective. 
In practice, however, this is highly non-trivial for two reasons. 
First, the model is not a transparent relay, but a stateful computation stage that continuously transforms human input into model output. Upstream timing and quality signals are therefore only indirect proxies for end-to-end impact, because model execution reshapes their downstream effects on latency, accuracy, and resource demand.
Second, the coordination mechanism must itself remain lightweight. 
Although semantically rich signals such as runtime model and task context~\cite{chen2026bits,wu2025chat} can inform optimization, their performance and implementation costs could easily overshadow the coordination gains.
We therefore need to expose sufficient cross-stage information for effective coordination without introducing expensive semantic reasoning on the critical path.

In this paper, we build \sys, an AI-native real-time communication system that explores lightweight cross-stage coordination among uplink transport, model serving, as well as downlink and playback.
Our first observation is that for uplink transport, \textit{model-aware source adaptation can be achieved without runtime semantic understanding}. For a given model, each modality configuration, defined by a distinct combination of video resolution, frame rate, and audio bitrate, exhibits reusable characteristics in model accuracy, network demand, and model-serving footprint, while the available network and inference budgets vary at runtime. We therefore profile these configuration-level characteristics offline and combine them with lightweight online estimates of network capacity and model-serving load to select the highest-accuracy configuration within both resource budgets.

Our second observation is that for model serving, \textit{urgency depends on both how far the model trails human input and how far its output stays ahead of playback}. In full-duplex interaction, human input can continue arriving while model output is being generated, delivered, and played, causing model serving to alternate between processing newly arrived input in the \textit{Listen} state and producing further output in the \textit{Speak} state. The urgency of these two states is fundamentally different and strongly shaped by the surrounding network path: during \textit{Listen}, uplink delay and accumulated input determine how far the model has fallen behind the user, whereas during \textit{Speak}, downlink delay and receiver playback determine how soon additional output is needed. We therefore derive state-specific urgency metrics to reflect both input staleness and output slack,
and map them into a common priority space to jointly schedule inference across both states. 

Our third observation is that for downlink delivery and playback, \textit{model-generated media is neither synchronized to the real-world timeline like live media nor fully available in advance like video-on-demand}. Instead, its timeline is shaped by model computation: the model can generate output well ahead of playback, each model response creates a new playback-start decision, and the availability of upcoming output becomes increasingly predictable as model serving progresses. These properties create distinct optimization opportunities along the downstream path. We therefore let the downlink send generated future content to the receiver as soon as it becomes available, select a per-response startup buffer that trades response latency for playback continuity, and instrument real-time model progress to predict upcoming arrivals and proactively adapt playback rate.

We implement \sys as an end-to-end prototype spanning a browser-side \emph{WebRTC} stack and a model-serving runtime. We evaluate \sys across diverse network conditions, dynamic bandwidth changes, and multi-session serving loads. 
Compared with prior solutions, \sys improves playback continuity and model accuracy by up to 49.0\% and 57.1\%, while maintaining low response latency. 
More broadly, our experience suggests that lightweight execution-level signals can provide sufficient coordination for AI-native real-time communication, and motivates richer AI-native transport interfaces beyond \emph{WebRTC} and \emph{WebSocket} abstractions.

%% file: tex/2-background.tex
\section{Motivation}

\label{sec:background-omni}

\subsection{Background: Full-Duplex Omni Models}
Full-duplex omni models continuously consume multimodal streams such as audio, video, and text, while generating multimodal responses in real time.
Crucially, deploying these models is not the same as placing a traditional turn-based LLM inside a two-way streaming setup.
A turn-based LLM typically follows a fixed cycle: it receives a request, runs inference, and returns a response.
By contrast, a full-duplex model has no predefined turn boundary: it keeps listening even while it is speaking, allowing newly arriving evidence to immediately influence what the model does next as an interaction unfolds.
The model can therefore continuously decide whether to listen, speak, pause, continue, interrupt, or redirect its response, enabling natural turn-taking, user barge-in, short backchannel acknowledgments, and proactive reactions to changes in the live video scene.

Representative systems pursuing full-duplex omni interaction include GPT-Live, Gemini Live,  MiniCPM-o, SeedRealtime, among many others ~\cite{google_gemini_live,openai2026gptlive,team2026qwen3,cui2026minicpm,glm_realtime,seedrealtime}.
Beyond changing how interaction unfolds, these systems are also rethinking the model architecture underneath it.
SeedRealtime, for example, moves beyond cascaded speech recognition, visual understanding, and speech synthesis by natively modeling multimodal context and timing within a unified architecture~\cite{seedrealtime}.
Full-duplex models are also becoming agentic: GPT-Live, for example, can invoke external tools or asynchronously delegate demanding reasoning tasks to a more capable backend model without interrupting the live conversation~\cite{openai2026gptlive}.

\begin{figure}[t]
  \centering
  \includegraphics[width=0.46\textwidth]{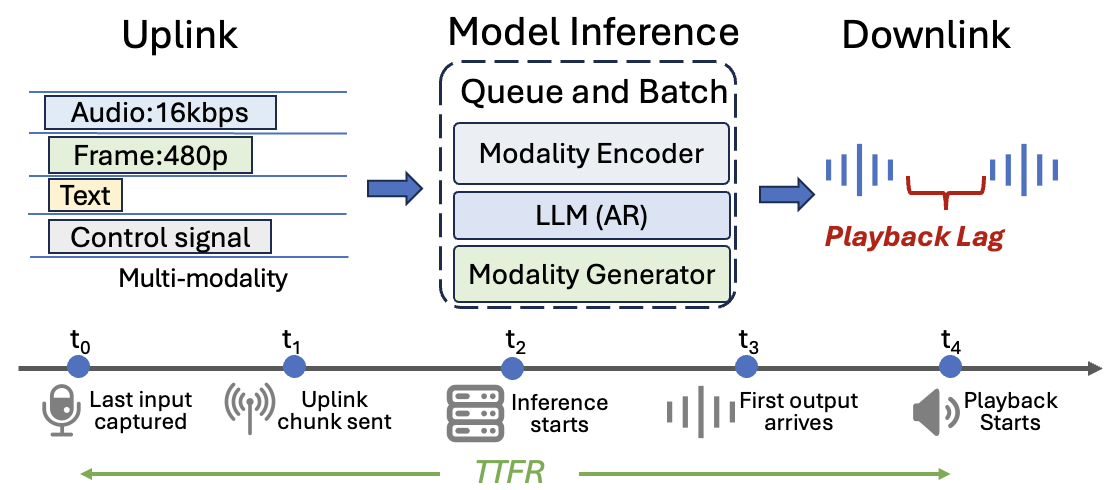}
  \vspace{-2mm}
  \caption{Full-duplex omni-model transport flow.}
  \label{fig:2.1}
\end{figure}

As illustrated in Figure~\ref{fig:2.1}, full-duplex omni-models continuously process multimodal uplink streams, including speech, video, text, and control events, delivered over transports such as \emph{WebRTC} or \emph{WebSocket}. 
On the server, modality-specific encoders first map incoming audio and video into embedding representations consumed by the autoregressive LLM. The LLM integrates these representations with the interaction history to perform semantic understanding and response planning. During interaction, the model operates in one of two states: \textit{Listen}, where it processes incoming media and updated context without producing output, and \textit{Speak}, where the LLM generates response tokens that are subsequently rendered into audio by the Text-to-Speech (TTS) module and streamed to the receiver for playback.
We characterize interaction QoE using two primary metrics: \textit{time to first response} (TTFR), which measures the delay from an interaction trigger to the start of playback, and \textit{deadline misses} (DM), which capture output that arrives too late to sustain continuous playback and thus causes audible gaps or glitches.

\begin{figure}[t]
  \centering
  \includegraphics[width=0.47\textwidth]{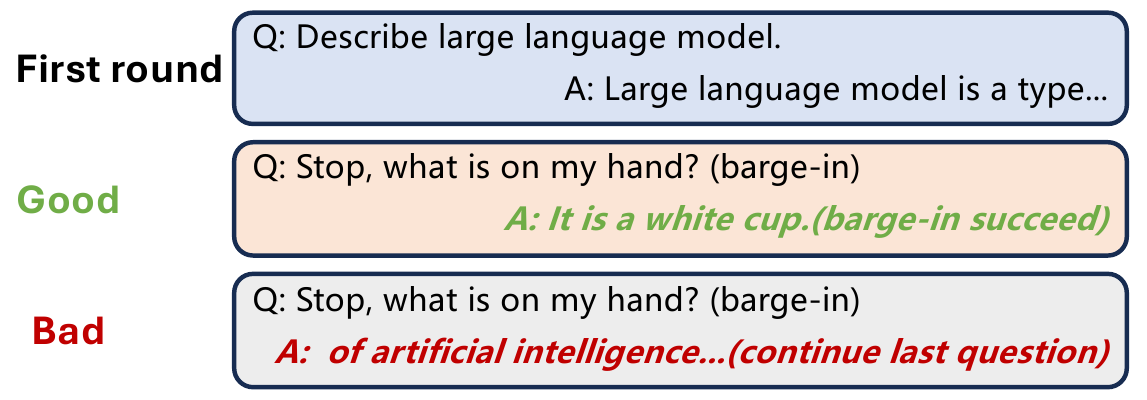}
  \caption{A barge-in example.}
  \label{fig:bargein}
\end{figure}

\begin{table}[t]
\centering
\caption{Barge-in latency by network condition.}
\vspace{-2mm}
\label{tab:bargein-latency}
\small
\setlength{\tabcolsep}{4pt}
\begin{tabular}{lcccc}
\toprule
\textbf{Metric} & \textbf{Good} & \textbf{Constrained} &
\textbf{Limited} & \textbf{Bad} \\
\midrule
Bandwidth (Mbps) & 20 & 10 & 5 & 2.5 \\
RTT (ms) & 20 & 40 & 80 & 160 \\
Jitter (ms) & 0 & 5 & 10 & 20 \\
Barge-in TTFR (ms) & 542.7 & 686.6 & 1202.9 & 5040.9 \\
\bottomrule
\end{tabular}
\end{table}

In this uplink--model--downlink closed loop, both network and model processing are key determinants of interaction QoE. Uplink delay postpones when new inputs reach the model, while inference and queueing delay determine how quickly the model can react; downlink delay further affects when the resulting output reaches the receiver. Together, these factors directly shape TTFR and deadline misses. Moreover, because continuously arriving inputs update the model state, network delay can also change model behavior rather than merely delaying delivery. For example, a barge-in must reach the inference loop promptly for the model to stop speaking and attend to the new input. As shown in Figure~\ref{fig:bargein} and Table~\ref{tab:bargein-latency}, network degradation in the MiniCPM-o-4.5 demo~\cite{cui2026minicpm} increases barge-in latency from 542.7~ms to 5040.9~ms, causing the model to continue an obsolete response instead of switching to the user's new visual question.

\input{tex/2.2-observation}

%% file: tex/2.2-observation.tex
\subsection{Observations and Insights}

AI-native interactions connect model-facing uplink transport, shared model inference, and model-sourced downlink and playback. These stages have different requirements for media quality, resource demand, and response timing. Their decisions are also coupled, as input configurations affect network load, response accuracy, and model-serving load, while model execution determines when output becomes available for downlink and playback. End-to-end optimization must therefore coordinate distinct requirements across stages. We next examine the cross-stage information required by different stages, the limitations of existing local mechanisms, and opportunities for lightweight cross-stage coordination.

\begin{figure}[t]
  \centering
  \includegraphics[width=0.46\textwidth]{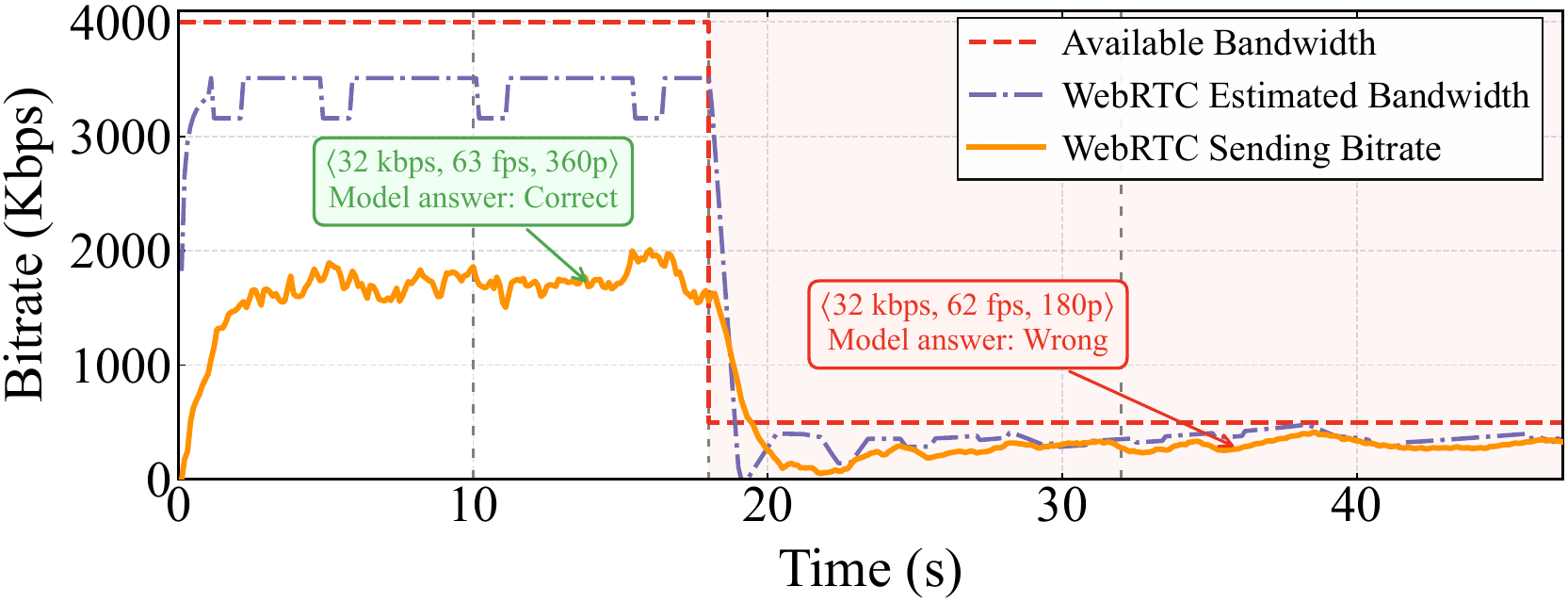}
  \caption{\emph{WebRTC} adaptation under network fluctuations degrades model accuracy. }
  \label{fig:motivation1}
\end{figure}

\noindent\textbf{Uplink transport.}
\noindent Uplink transport determines what information the model receives, as well as the network and model-serving resources required to transmit and process the input. Unlike conventional RTC, where source configurations primarily trade media quality against network capacity, in AI interactions they also shape model response and inference workload. Source adaptation must therefore jointly account not only for network capacity, but also for model-facing dimensions such as model accuracy and model-serving load. We next examine these two new dimensions in turn.

In terms of model accuracy, Figure~\ref{fig:motivation1} shows that when available network bandwidth drops to 500~kbps, \emph{WebRTC} reduces the aggregate source bitrate under its default configuration, and the model produces an incorrect response. However, we observe that under the same bandwidth budget, another configuration with 12~kbps audio and 720p video at 1~fps produces a correct response. This shows that network consumption alone does not identify which configuration best preserves model accuracy.
In terms of model-serving load, we observe that configuration choices such as frame rate can significantly affect the input token rate. As input token rate increases, the model-serving capacity may no longer sustain the input demand, causing queue buildup and increasing TTFR. 
This shows that the network is not the only resource bottleneck affected by uplink decisions: network-only adaptation cannot respond when model-serving capacity is under pressure.

Now that we know source configurations can affect model accuracy and model-serving load, the next question is how to select the configuration that achieves the highest possible accuracy under the current resource budgets. Network and model-serving feedback can reveal the available budgets, but they cannot determine which feasible configuration best preserves accuracy. Resolving this requires model-aware guidance. Existing model-facing transport systems derive such guidance through online model inference~\cite{wu2025chat,wu2026artic,meng2026sema}, for example by estimating content importance or model confidence at runtime. However, obtaining such model awareness can introduce substantial inference overhead on the critical path. For example, \textsc{Artic}~\cite{wu2026artic} uses model-derived confidence and predicted region importance to adapt video transport, incurring 27.13\% additional inference overhead. 

Practical uplink adaptation therefore needs a lightweight way to obtain the model awareness required to select the highest-accuracy configuration under dynamic resource constraints. 
Our key observation is that this guidance need not be derived anew from every live interaction. For a fixed model, the network and inference demands of a source configuration are determined by its encoding and model-processing characteristics, while configuration-dependent accuracy exhibits reusable trends across user inputs. This creates an opportunity to characterize the configuration space ahead of time and reuse that information during runtime adaptation.

\begin{requirementbox}
\textbf{Insight 1:} Reusable offline characterization of how source configurations affect model accuracy and resource demand enables lightweight model-aware uplink adaptation.
\end{requirementbox}

\begin{figure}[t]
  \centering
  \includegraphics[width=0.499\textwidth]{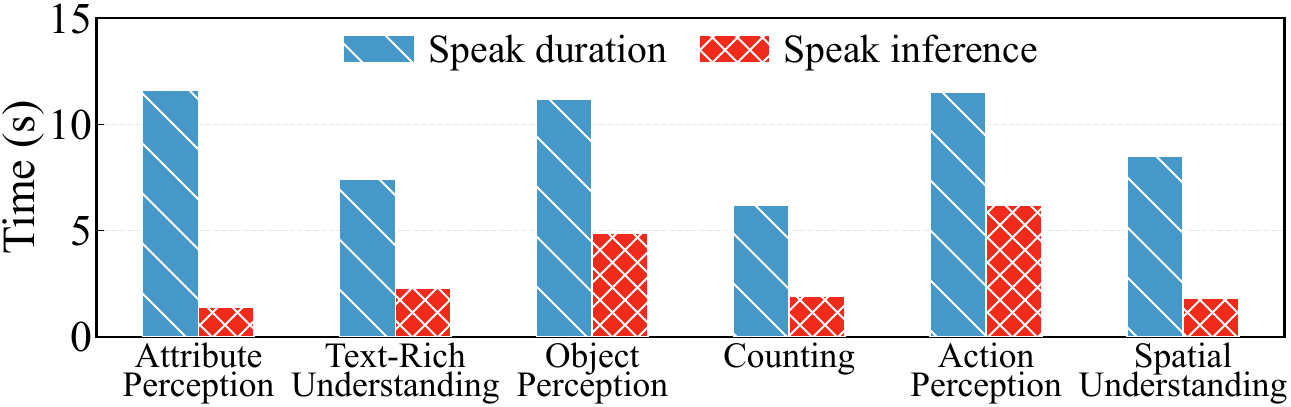}
  \vspace{-6mm}
  \caption{Full-duplex omni-model speak budget.}
  \label{fig:motivation2}
\end{figure}

\noindent\textbf{Model serving.} At the center of the interaction loop, model serving must keep pace with both live human input and the playback consumption of model output. As sessions transition between \textit{Listen} and \textit{Speak}, their scheduling urgency therefore follows two different timelines: how far \textit{Listen} trails the live input, and how far \textit{Speak} generated output remains ahead of playback. During \textit{Listen}, uplink delay and unprocessed input cause the model state to lag behind the live input timeline. Additional waiting further increases input staleness, postponing model-state updates and potentially increasing TTFR. During \textit{Speak}, as Figure~\ref{fig:motivation2} shows, a model invocation can generate media covering a playback interval substantially longer than its execution time. A \textit{Speak} invocation therefore only needs to complete early enough for its output to cross the downlink and reach the receiver before the existing buffers are exhausted; earlier execution provides little additional benefit, while missing this deadline causes a playback gap.

The model-serving scheduler must compare accumulated \textit{Listen} staleness with remaining \textit{Speak} slack, but these quantities have fundamentally different relationships to urgency. During \textit{Listen}, urgency increases as input staleness accumulates, whereas during \textit{Speak}, urgency remains low while sufficient playback slack exists and rises sharply as that slack is exhausted. Scheduling the two states in isolation does not solve this problem. For example, prioritizing all \textit{Speak} sessions can delay stale inputs even when buffered output permits inference to be deferred, while statically allocating resources between the two states cannot track their changing demands. We therefore need to map each state's timing signal into an urgency measure that reflects its own dynamics, and then translate these heterogeneous urgencies into a common priority space for inference scheduling.

\begin{requirementbox}
\textbf{Insight 2:} Network-aware inference scheduling requires mapping transport- and playback-informed \textit{Listen} staleness and \textit{Speak} slack into a common priority space.
\end{requirementbox}

\begin{figure}[t]
  \centering
  \includegraphics[width=0.46\textwidth]{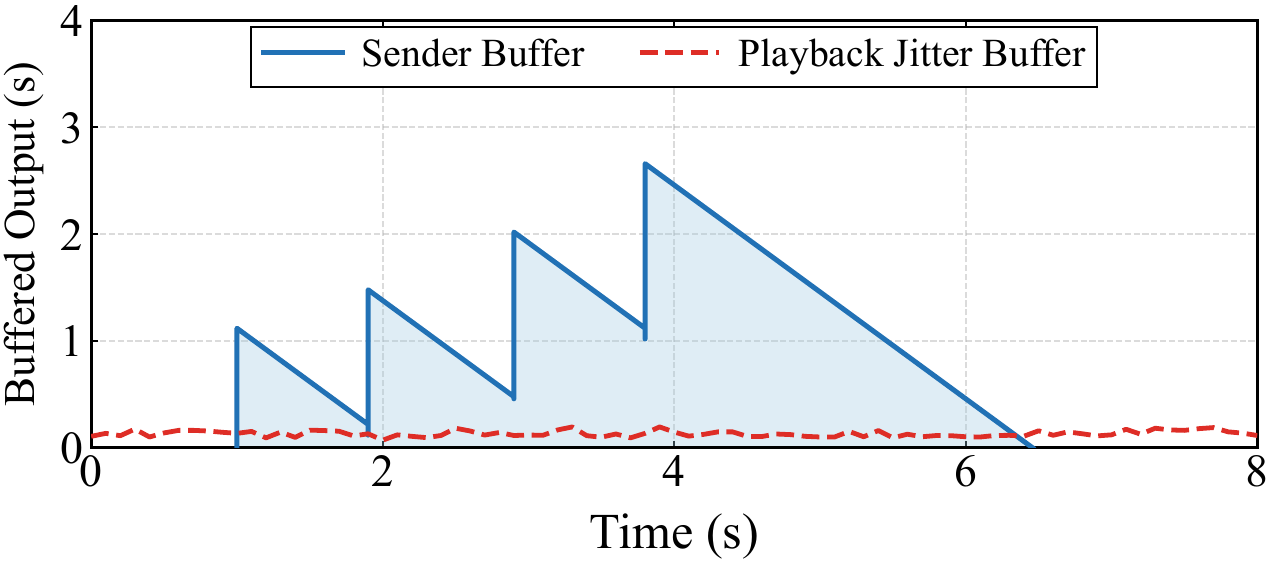}
  \vspace{-2mm}
  \caption{\emph{WebRTC} pacing delays generated media.}
  \label{fig:motivation31}
\end{figure}

\begin{figure}[t]
  \centering
  \includegraphics[width=0.46\textwidth]{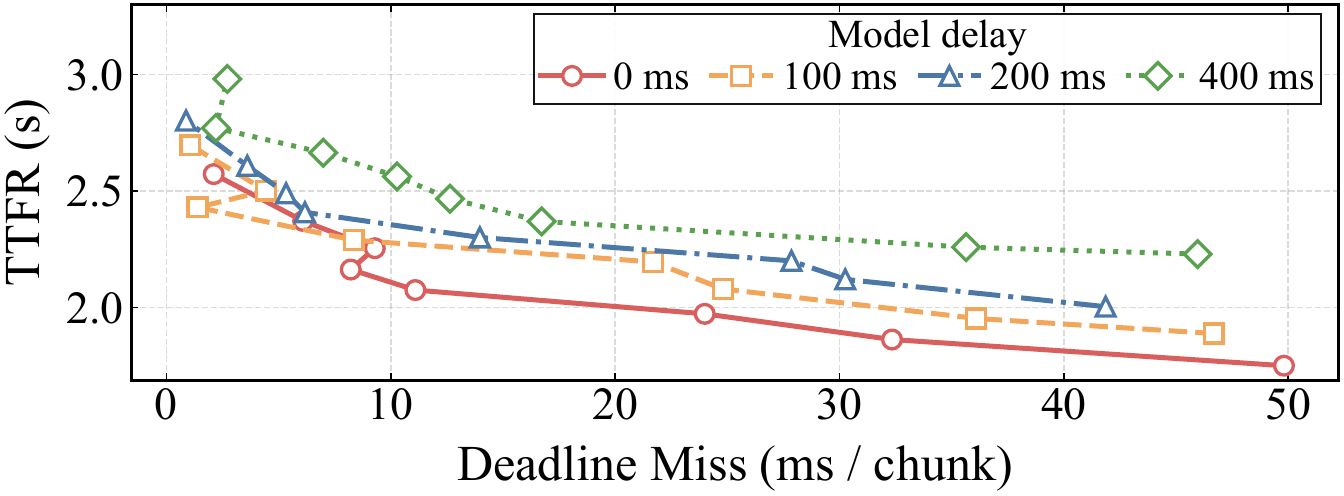}
  \vspace{-2mm}
  \caption{TTFR-DM tradeoff under different model delays with 100--800 ms startup buffers.}
  \label{fig:motivation32}
\end{figure}

\noindent\textbf{Downlink and playback.}
Full-duplex AI transport is asymmetric. Uplink media is continuously produced by the human user and naturally follows a live-streaming timeline. In contrast, the availability of downlink media is shaped by model computation, so generated output can become available well ahead of playback. This creates a fundamental mismatch with conventional real-time communication, which assumes that media becomes available along its playback timeline. As Figure~\ref{fig:motivation31} shows, \emph{WebRTC} releases model-generated future content gradually even when network capacity permits earlier transmission. Content therefore remains at the sender despite already being available for future playback, and may miss its playback deadline if bandwidth subsequently decreases. This suggests an opportunity to decouple content availability from live-media pacing, and transmit generated future content through downlink whenever network capacity permits, allowing the receiver to build playback slack in advance.

Additionally, each model response creates a new decision of when to start playback. Waiting before playback allows arriving content to accumulate in a startup buffer, increasing TTFR but helping sustain playback through subsequent arrival gaps~\cite{yan2012analytical}. As Figure~\ref{fig:motivation32} shows, different generation gaps under the same network conditions require different startup buffers to meet the same DM target. A startup decision based only on network conditions may therefore be overly conservative or aggressive.
After playback starts, conventional jitter-buffer control adjusts playback around a target occupancy using receiver-side observations~\cite{webrtc}. However, without direct visibility into inference progress, it may accelerate playback after a generation burst even when the buffered content is needed to bridge a long upcoming gap. Together, these problems suggest that playback decisions should account for variability from both model generation and network delivery.

\begin{requirementbox}
\textbf{Insight 3:} 
The availability of model-generated media is shaped by computation rather than a live timeline, unlocking generation-aware downlink delivery and playback.
\end{requirementbox}

%% file: tex/3-overview.tex
\subsection{System Overview}

\begin{figure}[t]
  \centering
  \includegraphics[width=0.48\textwidth]{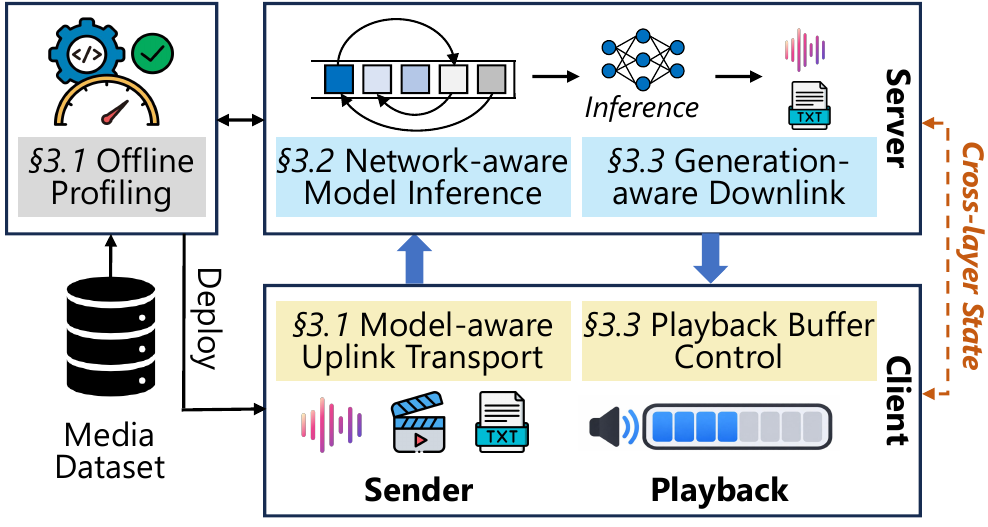}
  \caption{\sys overview.}
  \label{fig:overview}
\end{figure}

As illustrated in Figure~\ref{fig:overview}, \sys coordinates transport, model inference, and playback through three components.

(1) \emph{Model-aware uplink transport.}
Model-specific configuration characteristics can be profiled independently of time-varying resource availability. Offline profiles capture model accuracy, network demand, and inference demand of each configuration; at runtime, it selects the most accurate configuration within budgets without online semantic inference.

(2) \emph{Network-aware model inference.}
\textit{Listen} staleness and \textit{Speak} slack have opposite relationships to urgency and evolve along different timelines, making static policies ineffective. This component maps these signals into a common priority space that enables joint scheduling across states to reduce TTFR while avoiding playback deadline misses.

(3) \emph{Generation-aware downlink and playback.}
Model-generated content can be delivered ahead of playback, while arrival history and model progress provide complementary signals for playback control. Generated chunks are submitted for transmission once available, historical arrivals guide startup buffering, and model-progress signals combined with network feedback enable proactive playback-rate adaptation.

Cross-layer feedback enables closed-loop coordination among these components: model profiles and serving backpressure guide uplink adaptation, generation progress guides playback control, and input and playback states guide inference scheduling. Together, they coordinate transport, computation, and playback to improve end-to-end interaction quality.

%% file: tex/4-design-3.tex
\section{System Design}

\subsection{Model-Aware Uplink Transport}
\label{sec:sender-side-transport}

\begin{figure}[t]
  \centering
  \includegraphics[width=0.48\textwidth]{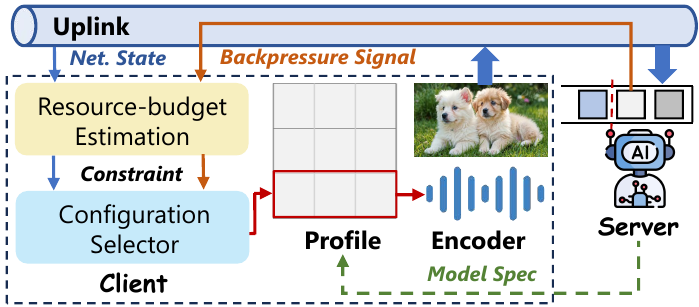}
  \vspace{-4mm}
  \caption{Model-aware uplink transport.}
  \label{fig:sender}
\end{figure}

\noindent For uplink transport, \sys aims to maximize model accuracy while avoiding network congestion and model-serving overload. As illustrated in Figure~\ref{fig:sender}, the server-provided model specification defines the candidate source configurations and guides offline profiling of their accuracy, network demand, and inference demand. The resulting profile is deployed at the client. At runtime, the resource-budget estimation uses network feedback and model-wide backpressure to update the network and inference budgets, respectively. The configuration selection consults the profile to select the configuration with the highest profiled accuracy within both budgets and applies it to the media encoder before transmission.

\noindent\textbf{Model specification.}
Different models support different input modalities and configuration ranges. The models' multimodal understanding capabilities influence how configuration changes affect model accuracy, while their preprocessing and tokenization rules determine the corresponding inference workload. \sys therefore defines a model specification for each supported model to establish the candidate configuration space $\mathcal{C}$ and guide offline profiling.
Figure~\ref{fig:model-centric-transport-spec} shows a specification for MiniCPM-o. The \texttt{Input} field specifies the supported modalities and their configuration ranges, such as audio bitrates from 6 to 48 kbps. The \texttt{Inference} field identifies accuracy-sensitive and inference-latency-sensitive configuration dimensions. Under this model, frame rate is the only configuration dimension that changes the input token rate, so \texttt{latency\_dims} contains only \texttt{fps}.

\input{tex/model-spec}

\noindent\textbf{Offline accuracy and resource profiling.}
For each configuration, \sys profiles model accuracy and derives inference and network demands offline, enabling runtime configuration selection without additional inference on the critical path. 

\begin{figure}[t]
  \centering
  \begin{minipage}[t]{0.493\linewidth}
    \centering
    \includegraphics[width=\linewidth]{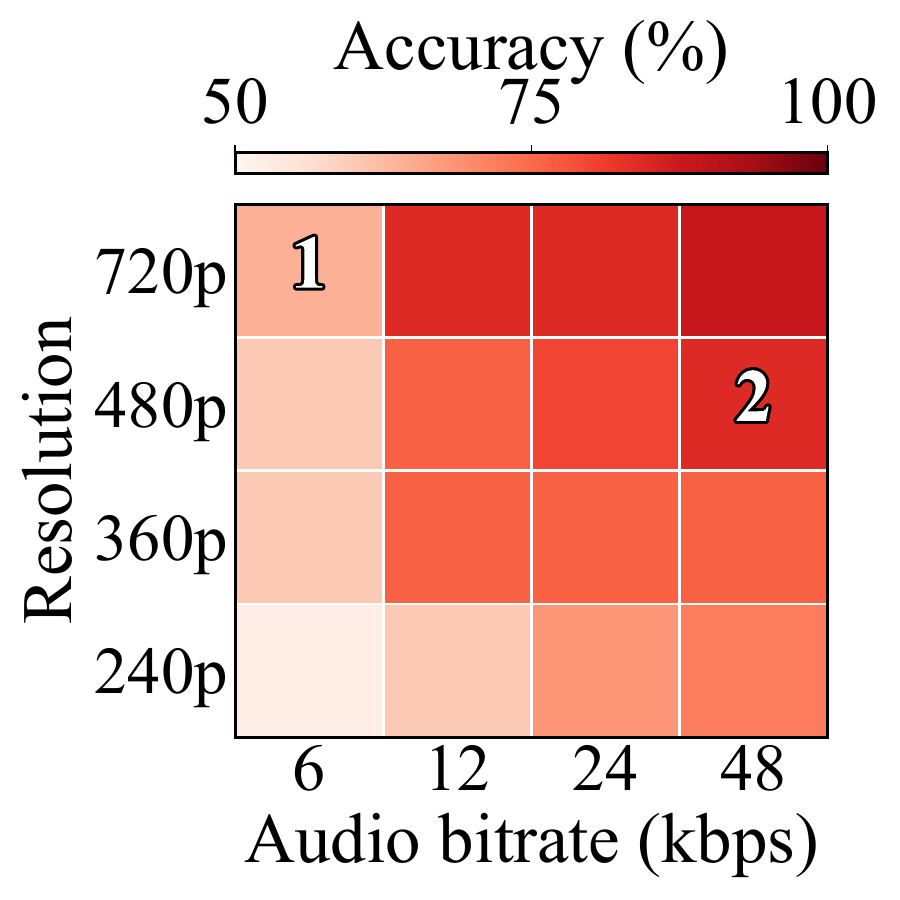}
    \vspace{-6mm}
    \subcaption{Heat map.}
    \label{fig:heatmap}
  \end{minipage}
  \hfill
  \begin{minipage}[t]{0.493\linewidth}
    \centering
    \includegraphics[width=\linewidth]{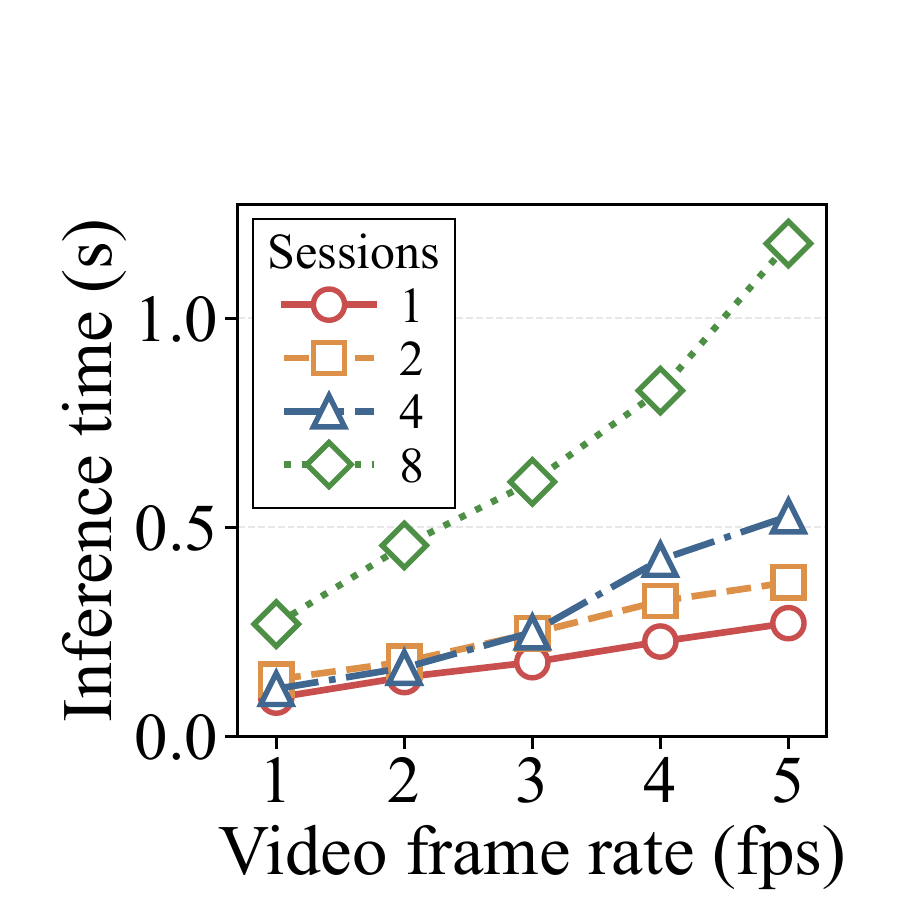}
    \vspace{-6mm}
    \subcaption{Inference time.}
    \label{fig:fps}
  \end{minipage}
  \vspace{-4mm}
  \caption{Offline profiling.}
  \label{fig:largescale}
\end{figure}

(1) \emph{Model accuracy.}
Selecting a higher-bitrate configuration based on network capacity may not improve model accuracy. As highlighted in Figure~\ref{fig:heatmap}, configuration 1 has higher total bitrate but lower model accuracy than configuration 2. The sender therefore needs an explicit configuration-accuracy mapping to identify configurations that improve model accuracy within the available resource budgets.

To avoid additional model inference on the critical path, \sys seeks to establish a reusable configuration--accuracy mapping offline. For a fixed model, we compare the accuracy of the same configurations on profiling and unseen media. Figure~\ref{fig:profile_split} shows a strong positive correlation (pooled Pearson $r=0.80$), indicating that configurations with higher profiling accuracy tend to achieve higher accuracy on unseen media. This result supports using offline measurements as a statistical accuracy reference for runtime configuration selection.
To construct this mapping, the profiler evaluates combinations of video resolution, frame rate, and audio bitrate by replaying the same large corpus of continuous audio-visual streams through the model. For each configuration $c$, it records the aggregate model accuracy $A_m(c)$, computed using normalized benchmark-specific metrics.
For MiniCPM-o,  Figure~\ref{fig:heatmap} shows that both video resolution and audio bitrate can substantially affect model accuracy. This profile provides a measured accuracy reference for flexible selection across a broad configuration space.

(2) \emph{Inference demand.}
The sender needs a configuration--inference-demand mapping to identify configurations that fit the current inference budget. For model $m$, \sys uses the model specification to express each configuration's inference demand $I_m(c)$ in input tokens per second of media. For example, under MiniCPM-o preprocessing settings, only frame rate changes the input token rate. Figure~\ref{fig:fps} shows that model-serving latency increases with frame rate. \sys computes $I_m(c)$ by multiplying the fixed visual tokens per frame by the frame rate and adding the audio-token rate. 

(3) \emph{Network demand.}
Similarly, the sender maps each configuration to its network demand \(N(c)\), defined as the aggregate bitrate required under configuration \(c\), to determine which configurations fit the current network budget.

Together, these mappings form a model-specific configuration profile:
\[
    \mathcal{P}_m
=
\{(c,A_m(c),I_m(c),N(c))\mid c\in\mathcal{C}\}.
\]

The profile is deployed to the sender and reused across sessions. Runtime configuration selection can look up this profile without analyzing individual requests' semantics or invoking additional model inference.

\noindent\textbf{Online resource-budget estimation.}
Model-serving load and available bandwidth vary over time, requiring each session's inference and network budgets to adapt accordingly. \sys updates these budgets to track available capacity, aiming to sustain high throughput and fair resource sharing while avoiding network congestion and model-serving overload.

(1) \emph{Inference budget.}
When aggregate inference demand of all sessions exceeds the model-serving capacity, pending inputs accumulate in the model-side input buffer. The server monitors the aggregate input buffer occupancy $B^{in}_t$ across all sessions sharing the model-serving resources. It sets a shared backpressure signal $p_t=1$ when $B^{in}_t$ exceeds the threshold $T_B$ and $p_t=0$ otherwise, and piggybacks this signal on RTC feedback packets sent to senders.
Each sender maintains an inference budget $\bar{I}_t$ and updates it once per RTT based on a backpressure signal using bounded additive-increase, multiplicative-decrease (AIMD):
\[
\bar{I}_{t+1}
=
\begin{cases}
\rho\bar{I}_t,
& p_t=1,\\[3pt]
\bar{I}_t+\Delta_I,
& p_t=0,
\end{cases}
\]
where $0<\rho<1$ is the multiplicative decrease factor and $\Delta_I>0$ is the additive increase step. We clip $\bar{I}_{t+1}$ to the range $[I_{\min},I_{\max}]$ defined by the model specification. 

(2) \emph{Network budget.}
The sender uses the available sending bitrate estimated by \emph{WebRTC}'s congestion controller as the network budget $\bar{N}_t$. The controller updates this estimate using receiver feedback on packet-arrival timing and packet loss.

\noindent\textbf{Runtime configuration selection.}
As network conditions and model-serving load change, the sender tunes its configuration to maximize profiled accuracy within the current resource budgets. 
In each RTT round, the sender selects the accuracy-optimal configuration from the offline profile table by solving
\[
\max_{c\in\mathcal{C}}\ A_m(c) \quad
\text{s.t.}\ N(c)\leq\bar{N}_t,\ I_m(c)\leq\bar{I}_t.
\]
This choice achieves the highest profiled accuracy within the current resource budgets. 
The sender also supports alternative selection policies. For example, a cost-aware policy trades a small accuracy loss for lower resource demand, aiming to mitigate the latency impact of network and serving-load fluctuations.
In addition to the network and inference constraints, the cost-aware policy requires profiled accuracy to be at least $A_t^{\max}-\beta$, where $A_t^{\max}$ is the best feasible accuracy and $\beta$ is the accuracy tolerance. Among configurations satisfying these constraints, the sender selects the one with the lowest weighted sum of network and inference demand. 

\subsection{Network-Aware Model Inference}

\begin{figure}[t]
  \centering  \includegraphics[width=0.48\textwidth]{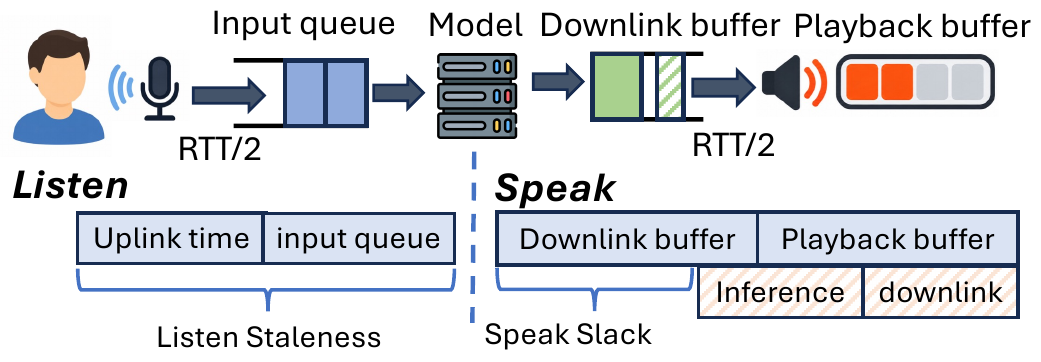}
  \vspace{-4mm}
  \caption{Listen staleness and speak slack.}
  \label{fig:design2}
\end{figure}

Sessions in different states interact with the network in different ways, making their scheduling urgency difficult to compare directly. \sys therefore maps their urgency into a common priority space and then selects the highest-priority sessions for each inference batch, aiming to reduce tail TTFR without increasing DM.

\noindent\textbf{Priority mapping.}
Figure~\ref{fig:design2} illustrates the components of \textit{Listen} staleness and \textit{Speak} slack.
During \textit{Listen}, upstream network delay and input accumulation increase staleness and prolong TTFR. The scheduler should assign higher priority to sessions whose processed input falls further behind the live input timeline.
\sys therefore assigns a priority that increases continuously with staleness:
\[
U_l=B^{\mathrm{in}}+\mathrm{RTT}/2,
\qquad
P_{\mathrm{l}}=\frac{U_l}{U_l+1},
\]
where $B^{\mathrm{in}}$ is the media duration of unprocessed input and $\mathrm{RTT}/2$ approximates the one-way network delay. With positive $U_l$ expressed numerically in seconds, $P_{\mathrm{l}}\in(0,1)$, and the mapping preserves the staleness ordering.

For \textit{Speak}, completing inference earlier provides little additional playback benefit as long as the next output arrives before buffered content is exhausted. Missing this deadline, however, causes a playback gap and sharply degrades QoE. 
To capture this change, \sys assigns a step-function priority that remains low while scheduling slack is sufficient and jumps to the highest level when the slack reaches a threshold:
\[
U_s = B^{\mathrm{out}}+B^{\mathrm{play}}-\mathrm{RTT}/2-R^{\mathrm{inf}},\quad
P_{\mathrm{s}} =
\begin{cases}
1,\ U_s\leq\theta,\\
0,\ U_s>\theta.
\end{cases}
\]
Here, $B^{\mathrm{out}}$ and $B^{\mathrm{play}}$ are the media durations buffered at server and receiver, and $R^{\mathrm{inf}}$ is the estimated remaining inference time needed to produce the next chunk. The threshold $\theta$ reserves time for preemption delay and estimation error.
These mappings give urgent \textit{Speak} sessions the highest priority, followed by \textit{Listen} sessions and then non-urgent \textit{Speak} sessions.

\input{tex/dsl3}

\noindent\textbf{Priority-based batching.}
At each scheduling event, the scheduler selects inference-ready sessions according to their mapped priorities.
As shown in Algorithm~\ref{alg:state-aware-batching}, the scheduler maintains the inference-ready session set $\mathcal{Q}$. For each session $u$, \textsc{RefreshSessionState} updates its interaction state, and \textsc{UpdateStaleness} or \textsc{UpdateSlack} refreshes the corresponding metric. \textsc{UpdatePriority} then computes $u.P_l$ or $u.P_s$ using Equation shown in priority mapping. \textsc{SelectTopK} selects up to $K_{\max}$ sessions in descending priority order. \textsc{ExecuteBatch} executes its next inference steps. Selected sessions are removed from the current ready set and re-enter it when further inference becomes ready.

Note that our batching policy naturally handles session-state transitions. When a session enters \textit{Speak} with little buffered output, it receives priority 1 to generate its initial output promptly. As generated content replenishes playback coverage and $U_s$ exceeds $\theta$, its priority drops to 0, allowing pending \textit{Listen} work to take precedence. When the session returns to \textit{Listen}, its priority is recomputed. These transitions require no separate scheduling rules.

\subsection{Generation-Aware Downlink and Playback}

\begin{figure}[t]
  \centering
  \includegraphics[width=0.36\textwidth]{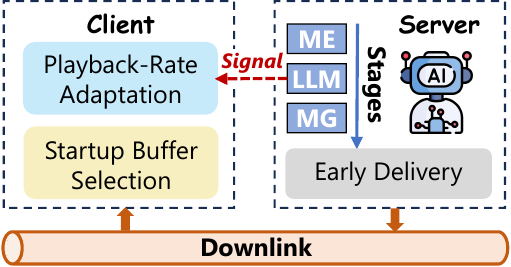}
  \vspace{-2mm}
  \caption{\sys's downlink and playback.}
  \label{fig:playback-overview}
\end{figure}

Unlike the uplink, which carries human-generated inputs to the model, the downlink delivers model-generated media to human users. \sys therefore adopts an \emph{asymmetric transport} design, tailoring downstream delivery and playback to bursty generation and human-facing QoE. As shown in Figure~\ref{fig:playback-overview}, the server delivers generated content early using available network capacity, while the client selects a per-response startup buffer to determine when playback starts. The server also reports generation progress before the next chunk is ready, enabling the client to adjust playback rate using both early model signals and network feedback.

\noindent\textbf{Early delivery of generated content.}
Holding generated future content at the sender can leave available network capacity unused. \sys therefore submits each media chunk to the transport as soon as it becomes available, without delaying its release according to the playback timeline. Actual transmission remains governed by the underlying congestion controller. The receiver buffers arriving chunks and controls playback independently, allowing content delivered early to bridge subsequent delivery gaps.
Even when a \textit{Speak} session is scheduled close to its playback deadline, the model's smallest media-output unit is produced as a burst of content for subsequent playback, as shown in Figure~\ref{fig:motivation31}. Thus, the early delivery still has a chance to exploit this already-generated content, and complements our inference scheduling policy. 

\noindent\textbf{Startup playback buffer selection.}
Early delivery may not prevent playback gaps when changes in network conditions or model-serving load cause long intervals between chunk arrivals. The receiver therefore selects a startup buffering time $b_0$ for each response using historical chunk-arrival observations, which capture both generation and network variability.

For each historical response, we construct a reference playback timeline that starts when the first playable chunk arrives and advances at normal speed. Let $Z$ denote a chunk's nonnegative lateness relative to this timeline, measured as the additional startup delay needed for that chunk to meet its playback deadline. Increasing the startup buffering time by $b$ delays the first response by the same amount, but ensures that all chunks with $Z\leq b$ arrive before their playback deadlines. Startup-buffer selection can therefore be viewed as choosing how much of the historical lateness distribution to cover.

\begin{figure}[t!]
  \centering
  \includegraphics[width=0.36\textwidth]{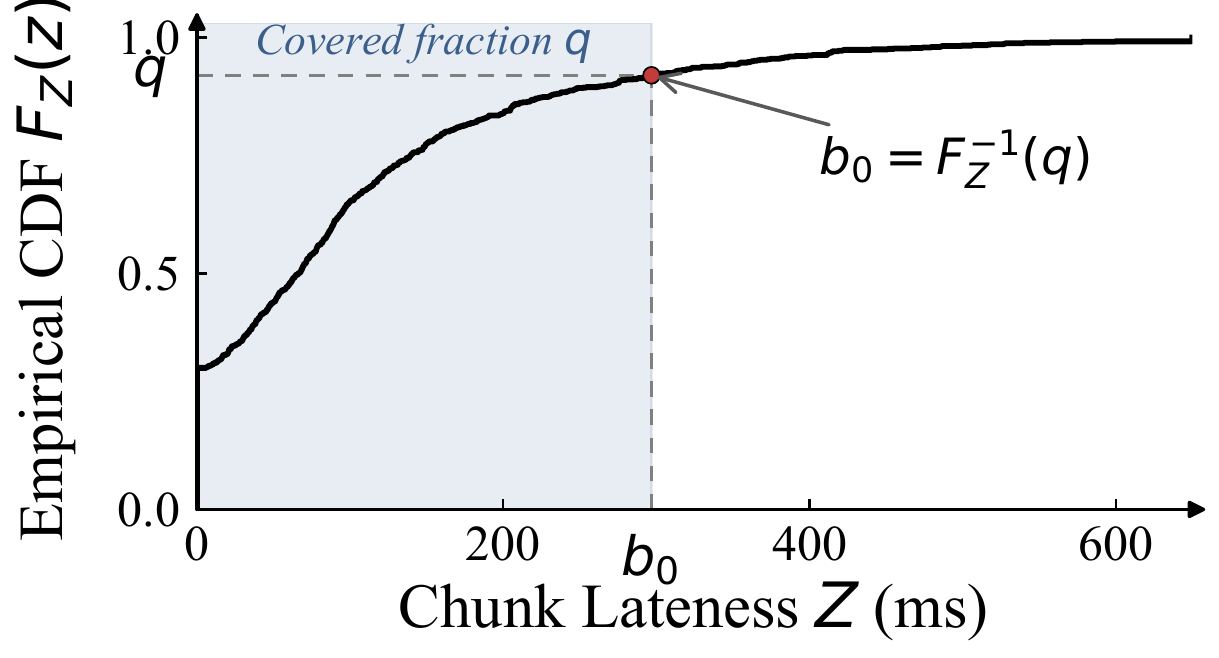}
  \vspace{-2mm}
  \caption{Startup buffer selection from the empirical chunk-lateness distribution.}
  \label{fig:design31}
\end{figure}

We use a QoE parameter $q\in[0,1]$ to control this trade-off between response latency and playback continuity. A larger $q$ favors continuity by covering a larger fraction of historically late chunks, while a smaller $q$ favors a shorter TTFR. As shown in Figure~\ref{fig:design31}, the receiver selects the corresponding quantile of the empirical lateness distribution:

\begin{equation}
b_0 = F_Z^{-1}(q),
\label{eq:startup-buffer}
\nonumber
\end{equation}
where $F_Z$ is the empirical cumulative distribution function (CDF) of historical chunk lateness. Thus, $b_0$ is the minimum startup buffer that covers a fraction $q$ of previously observed chunk lateness.
Once the first playable chunk arrives, the receiver waits $b_0$ before starting playback. This startup buffer captures the long-term trade-off between TTFR and playback continuity, while short-term variations within a response are handled separately through runtime playback-rate adaptation.

\noindent\textbf{Real-time playback-rate adaptation.}
Historical arrival statistics do not reveal the model's current generation progress, so we use an early model signal to guide real-time playback-rate adaptation. The serving pipeline has three stages. The modality encoder (ME) converts input media into representations for the LLM. After LLM inference processing, the modality generator (MG) converts the LLM output into playable media, such as text-to-speech (TTS) for audio.
The server sends an early signal to client once the ME and LLM processing required for the next chunk completes. The remaining MG execution time is comparatively stable in our serving setup and can be estimated through offline profiling. The sender combines this estimate with current network conditions to predict when the next chunk will reach the receiver.

\begin{figure}[htpb]
  \centering
  \includegraphics[width=0.36\textwidth]{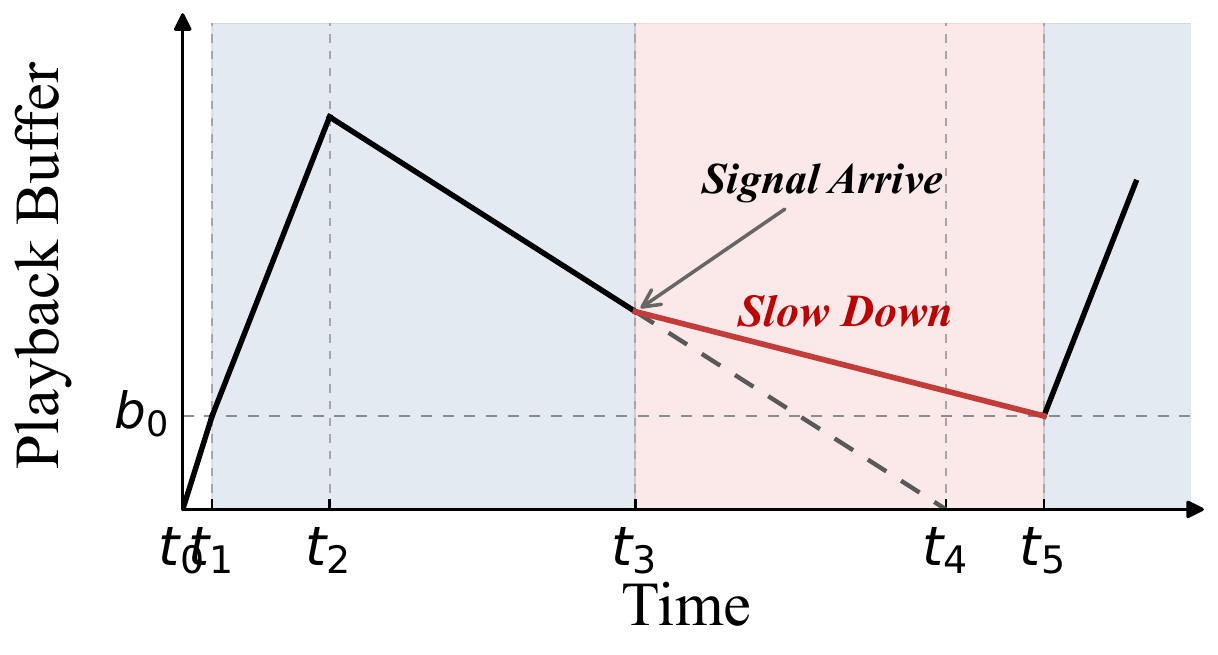}
  \vspace{-2mm}
  \caption{Playback-rate adaptation.}
  \label{fig:design32}
\end{figure}

Figure~\ref{fig:design32} shows how the model signal guides playback. Output begins arriving at $t_0$, playback starts at $t_1$, and the startup burst ends at $t_2$. At $t_3$, an early model signal combined with network information indicates that the next burst is expected at $t_5$. Continuing at normal speed would deplete the buffer at $t_4$, causing a playback gap. \sys therefore slows playback from $t_3$ to preserve a target reserve until the next burst arrives.
Let ${h}_t>0$ denote the predicted time until the next chunk arrives, and $B_t^{\mathrm{play}}$ the receiver buffer in media seconds. To maintain a reserve of $b_0$ before the predicted arrival, the playback rate is set to $r_t=(B_t^{\mathrm{play}}-b_0)/h_t$, bounded within $[r_{min}, r_{max}]$, where $r_t=1$ denotes normal speed.

Playback accelerates when the current buffer exceeds the amount needed to bridge the predicted gap and preserve the reserve, and slows when the gap requires more conservative consumption. The receiver updates this decision as new progress signals, network feedback, or chunks arrive. The reserve is a target at the next arrival time, not a buffer level maintained continuously.

%% file: tex/model-spec.tex
\begin{figure}[t]
    \centering
    \begin{mdframed}[style=background]
\begin{lstlisting}[basicstyle=\footnotesize\ttfamily, numbers=left]
Input:
  audio_bitrate:
    range: 6 48 default 24 kbps
  resolution:
    values: 240 360 480 720 default 480 px
  fps:
    range: 1 5 default 5 

Inference:
  latency_dims: [fps]
  acc_dims: [audio_bitrate, fps, resolution]
\end{lstlisting}
    \end{mdframed}
    \vspace{-4mm}
    \caption{An example of model specification.}
    \vspace{-2mm}
    \label{fig:model-centric-transport-spec}
\end{figure}

%% file: tex/dsl3.tex
\begin{algorithm}[t]
\caption{Priority-Based Inference Batch Scheduling}
\label{alg:state-aware-batching}
\begin{algorithmic}[1]
\Require Ready-sessions set $\mathcal{Q}$; maximum batch size $K_{\max}$

\While{$The\ Job\ Is\ Running$}
    \State $\mathcal{Q}\gets\mathcal{Q}\cup{\{Ready\  Sessions\}}$

    \ForAll{$u\in\mathcal{Q}$}
        \State
        $u.State\gets\textsc{RefreshSessionState}(u)$
        \If{$u.State=\textit{Listen}$}
            \State $\textsc{UpdateStaleness}(u.U_l)$
            \State $\textsc{UpdatePriority}(u.P_l)$ 
        \ElsIf{$u.State=\textit{Speak}$}
            \State $\textsc{UpdateSlack}(u.U_s)$
            \State $\textsc{UpdatePriority}(u.P_s)$ 
        \EndIf

    \EndFor
 
    \State $\mathcal{S}\gets\textsc{SelectTopK}(\mathcal{Q},K_{\max})$

    \If{$\mathcal{S}\neq\emptyset$}
        
        \State $\textsc{ExecuteBatch}(\mathcal{S})$
        \State $\mathcal{Q}\gets\mathcal{Q}\ - \mathcal{S}$
    \Else
        \State $Wait\ For\ Ready\ Event$
    \EndIf
\EndWhile
\end{algorithmic}
\end{algorithm}

%% file: tex/5-implementation.tex
\section{Implementation}

We implement \sys as a browser-side JavaScript software development kit (SDK) and a Python serving framework, comprising about 5.6~K and 8.4~K source lines, respectively, excluding tests, tools, and third-party code. The SDK establishes sessions, selects input configurations using network and inference feedback, and controls playback. The server assembles per-session media chunks, tracks input backlog and playback state, and connects to vLLM-Omni~\cite{vllm-omni}'s full-duplex runtime over \emph{WebSocket}. These measurements also inform per-session inference priorities and backpressure.

We use HTTP for \emph{WebRTC} offer--answer negotiation.
Audio and video travel over the Real-time Transport Protocol (RTP) using Opus and VP8, respectively; control and feedback use \texttt{DataChannel}. Our fork of aiortc~\cite{aiortc} adds transport-wide congestion-control feedback, Opus packet-loss concealment, and receiver telemetry. \sys adds an SDK control loop that uses transport statistics and server backpressure to adjust capture settings and RTP sender parameters. On the server, a \emph{WebRTC} handler converts decoded media into model input chunks and sends model-state signals. For generated speech, \sys sends chunks through \texttt{DataChannel} with best effort once they are ready. For controlled network emulation, the client and GPU server communicate through a Linux network-emulation gateway. We use Linux \texttt{Netem} on the gateway to independently shape uplink and downlink traffic, dynamically varying bandwidth, delay, jitter, and packet loss over time.

%% file: tex/6-evaluation.tex
\section{Evaluation}

\noindent\textbf{Experiment prototype.}
We conducted experiment using MiniCPM-o-4.5~\cite{cui2026minicpm}, an open-source full-duplex omni-modal model, deployed on an AWS instance with one NVIDIA L40S GPU (48~GB VRAM). The client and network-emulation gateway run on another cloud provider in the US East region, communicating with the server over the public Internet.

\noindent\textbf{Network settings.}
We configure four network profiles, L1-L4, to evaluate \sys under increasingly constrained network conditions. As summarized in Table~\ref{tab:network-profiles}, bandwidth decreases from 10 to 1.5~Mbps, while RTT increases from 40 to 200~ms and jitter from 0 to 40~ms.

\begin{table}[t]
\centering
\caption{Experiment network settings.}
\vspace{-2mm}
\label{tab:network-profiles}
\small
\setlength{\tabcolsep}{8pt}
\begin{tabular}{lcccc}
\toprule
\textbf{Metric} &
\textbf{L1} &
\textbf{L2} &
\textbf{L3} &
\textbf{L4} \\
\midrule
Bandwidth (Mbps) & 10.0 & 5.0 & 2.5 & 1.5\\
RTT (ms)       & 40  & 80  & 160  & 200 \\
Jitter (ms)      & 0   & 10  & 20  & 40 \\
\bottomrule
\end{tabular}
\vspace{-6pt}
\end{table}

\noindent\textbf{Benchmark construction.}
We construct our benchmark from \textsc{DeviBench}~\cite{wu2026artic} by evaluating its samples under different media configurations and retaining configuration-sensitive samples whose accuracy varies substantially across configurations, yielding 250 samples across multiple task categories. We convert the original text-based question--answer pairs into real-time audiovisual interactions by synthesizing the questions with TTS and inserting the resulting speech at predefined timestamps in the corresponding videos. We then split the benchmark in a 6:4 ratio, using 150 samples to construct the offline profiles and reserving the remaining 100 unseen samples for online evaluation. The profiles remain fixed throughout evaluation to assess their generalizability to unseen inputs.

\noindent\textbf{Baselines.}
We compare \sys against two end-to-end baselines: \emph{WebSocket}, which uses \emph{WebSocket} protocol for both uplink and downlink delivery, and \emph{WebRTC}, which uses \emph{WebRTC} for both directions. Both baselines use the default first-come, first-served (FCFS) scheduler in vLLM-Omni for model serving. In the figures, we abbreviate \emph{WebSocket} as WS and \emph{WebRTC} as WR.

\subsection{End-to-End Performance}

\begin{figure*}[t]  %
  \centering
  \includegraphics[width=0.99\textwidth]{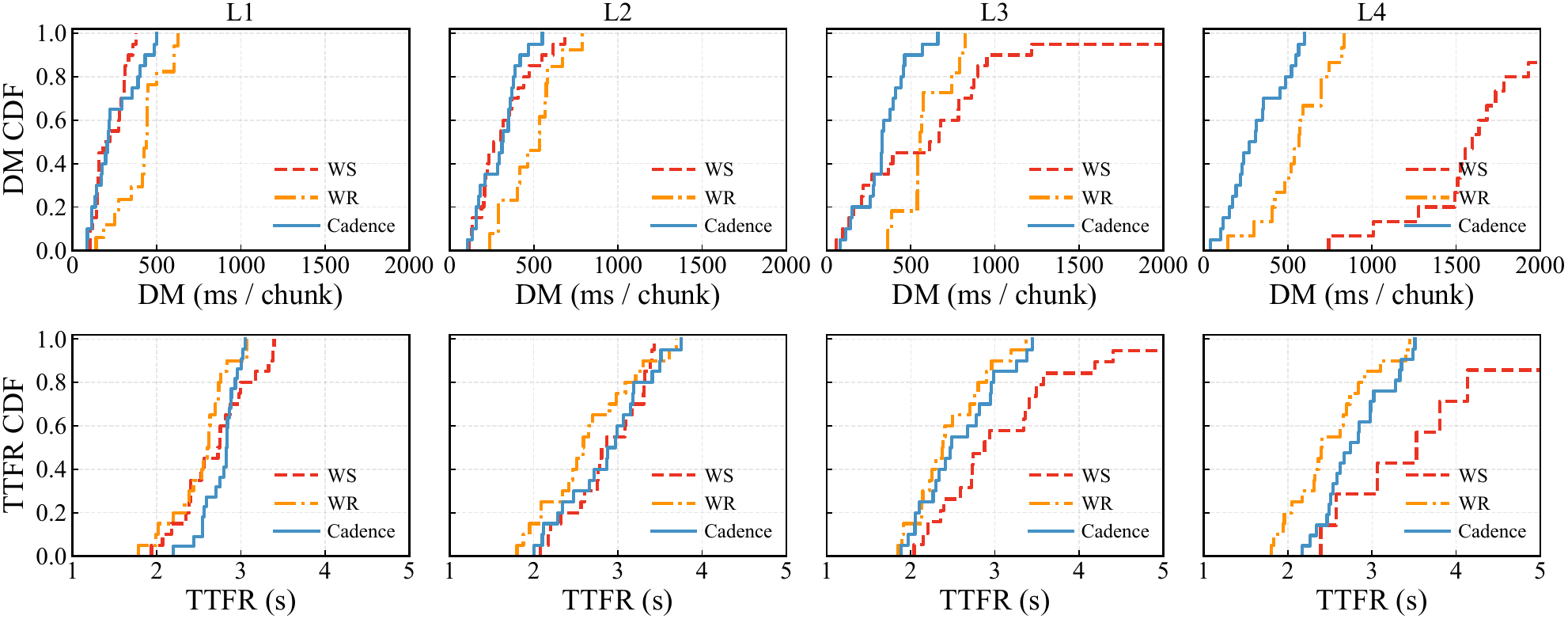}     
  \vspace{-2mm}
  \caption{DM and TTFR under various network conditions.}
  \vspace{-2mm}
  \label{fig:main_exp}
\end{figure*}

\begin{figure}[t]
  \centering
  \includegraphics[width=0.48\textwidth]{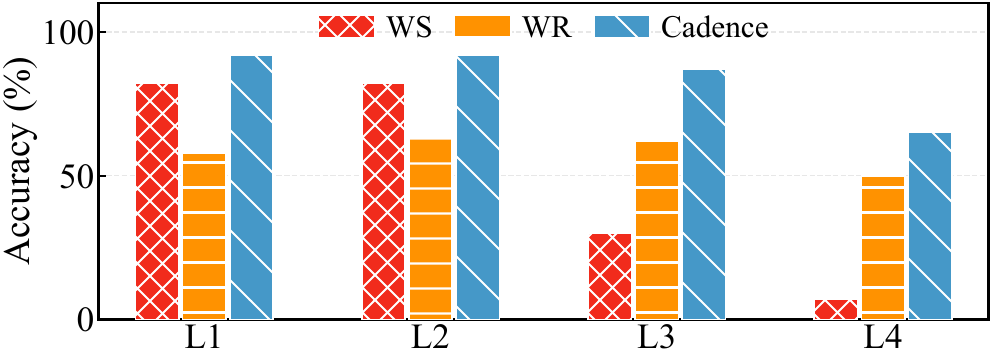}
  \vspace{-6mm}
  \caption{Model accuracy under various network conditions.}
  \label{fig:acc_eval}
\end{figure}

We evaluate the end-to-end performance of \sys against two baselines under four increasingly constrained network conditions. Figure~\ref{fig:main_exp} shows the CDFs of TTFR and DM, and Figure~\ref{fig:acc_eval} reports model accuracy under the same settings. Across these conditions, \sys achieves lower DM and higher model accuracy than the baselines while maintaining low tail TTFR. As network conditions deteriorate, \emph{WebSocket} exhibits substantial increases in TTFR and DM together with a sharp accuracy drop. \emph{WebRTC} maintains relatively stable TTFR, but experiences greater playback disruption and lower accuracy than \sys. 
Under the most constrained condition L4, \sys reduces median DM to 290~ms/chunk, compared with 1,537~ms/chunk for \emph{WebSocket} and 568~ms/chunk for \emph{WebRTC}, and improves model accuracy over the same baselines by 58 and 15 percentage points, respectively. These gains are achieved with only a 2.0\% increase in tail TTFR relative to \emph{WebRTC} and a 30.6\% reduction relative to \emph{WebSocket}.

These results are consistent with \sys's coordinated treatment of accuracy and resource demand. Offline profiles guide uplink configuration selection to preserve model accuracy under resource constraints. Network-aware inference scheduling and generation-aware downlink and playback coordinate computation and media consumption to balance TTFR and DM. The baselines' stage-local control loops do not jointly address these requirements.

\subsection{Effectiveness of Model-Aware Uplink}

\begin{figure}[t]
  \centering
  \includegraphics[width=0.48\textwidth]{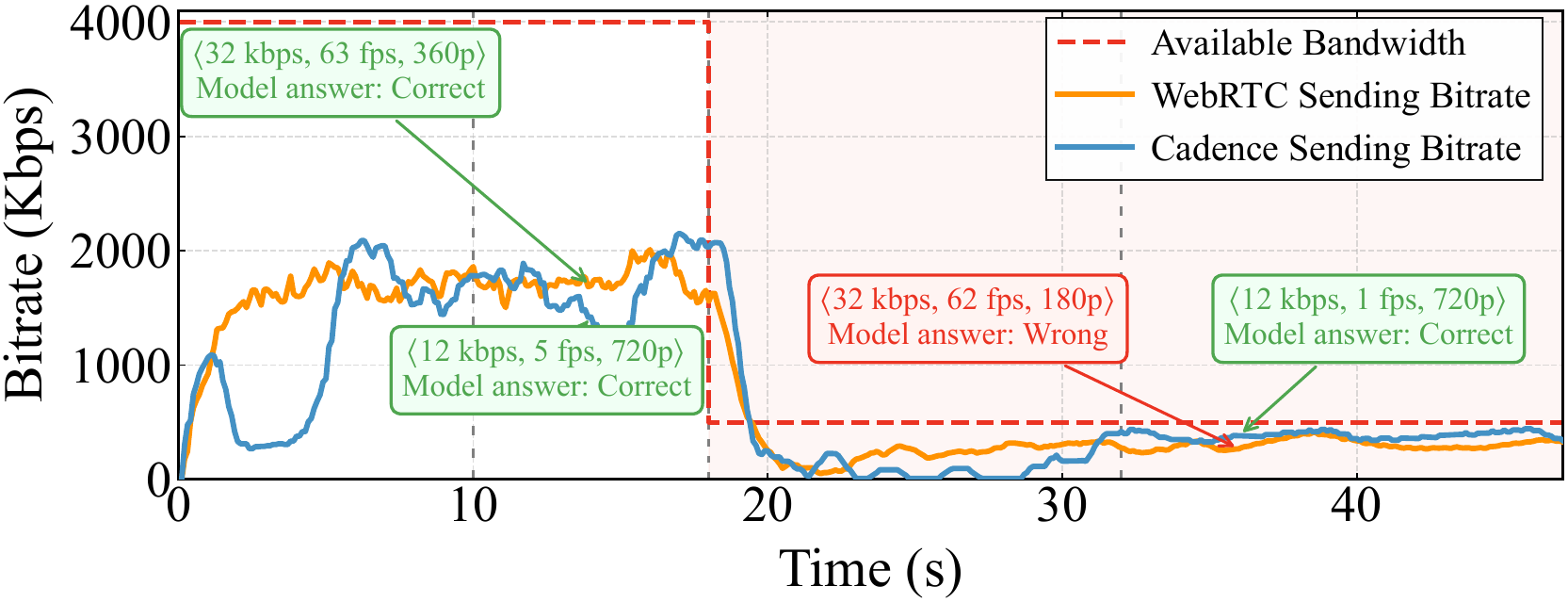}
  \vspace{-6mm}
  \caption{Real-time behavior under network fluctuation.}
  \label{fig:eval2}
\end{figure}

\begin{figure}[t]
    \centering
    \begin{subfigure}{\columnwidth}
        \centering
        \includegraphics[width=0.9\linewidth]{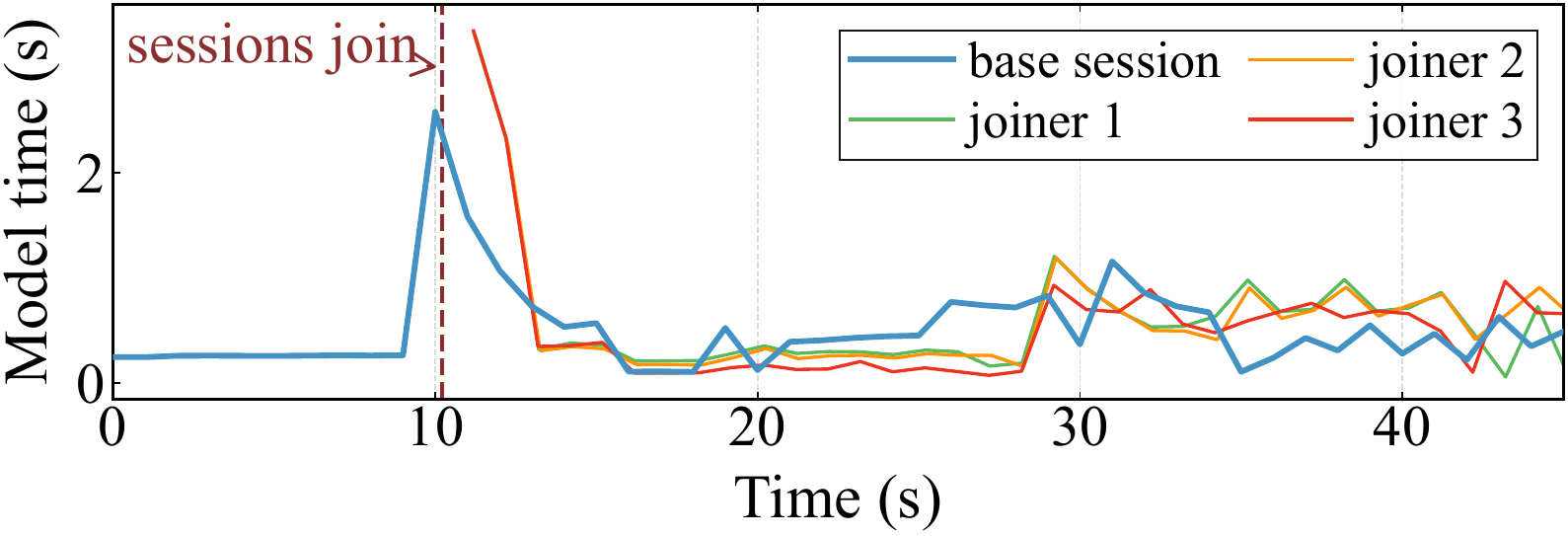}
        \vspace{-2mm}
        \caption{Model time.}
        \label{fig:figure20_inference}
    \end{subfigure}

    \begin{subfigure}{\columnwidth}
        \centering
        \includegraphics[width=0.9\linewidth]{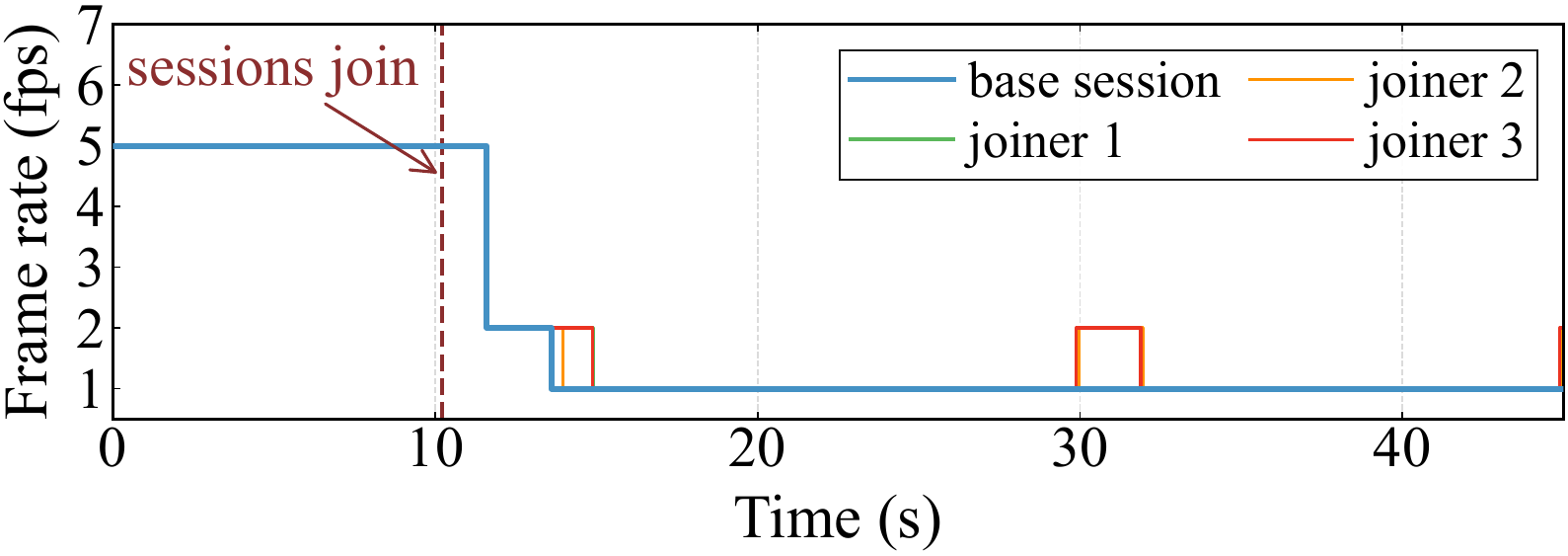}
        \vspace{-2mm}
        \caption{Input frame rate.}
        \label{fig:figure20_fps}
    \end{subfigure}

    \vspace{-2mm}
    \caption{Real-time behavior under GPU contention.}
    \label{fig:figure20}
\end{figure}

We then demonstrate \sys's ability to perform real-time, model-accuracy-aware transport under network fluctuations. In this experiment, \sys uses the accuracy-maximizing policy, selecting the configuration with the highest profiled accuracy that satisfies the current network and inference budgets. As Figure~\ref{fig:eval2} shows, when bandwidth suddenly drops from 4~Mbps to 500~Kbps, \emph{WebRTC} lowers its sending bitrate but produces an incorrect response with its model-unaware configuration. In contrast, \sys promptly switches to 12~kbps audio, 1~fps, and 720p video based on its offline configuration--accuracy profile. This timely adaptation demonstrates the low runtime overhead of configuration selection and preserves the correct response under the same bandwidth constraint.

We next evaluate how \sys adapts inference-latency-sensitive configurations to model-serving load. As shown in Figure~\ref{fig:figure20}, three additional sessions join at around 10~s, causing a sharp increase in model time (inference turnaround time) and indicating GPU backpressure. In response, the model-aware uplink transport reduces the input frame rate via AIMD from 5~fps to 2~fps and then to 1~fps, lowering per-session inference demand. As the GPU load subsides, inference turnaround time quickly returns to a stable level. The uplink subsequently probes for available serving capacity by additively increasing the frame rate, while multiplicatively decreasing it again when backpressure reappears. This result demonstrates that \sys can dynamically adapt input load to GPU serving capacity without explicit knowledge of the model server's internal state.

\subsection{Effectiveness of Network-Aware Inference}

\begin{figure}[t]
  \centering
  \begin{minipage}[t]{0.49\linewidth}
    \centering
    \includegraphics[width=\linewidth]{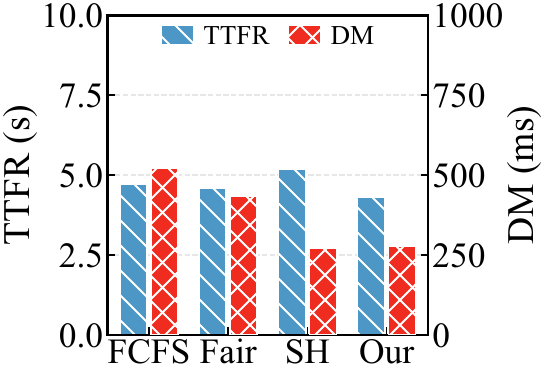}
    \vspace{-6mm}
    \subcaption{4 Sessions}
    \label{fig:4sessions}
  \end{minipage}
  \hfill
  \begin{minipage}[t]{0.49\linewidth}
    \centering
    \includegraphics[width=\linewidth]{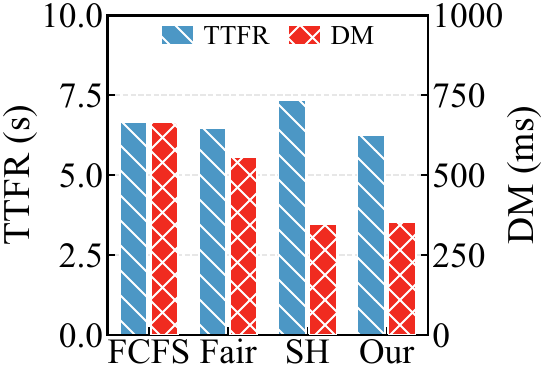}
    \vspace{-6mm}
    \subcaption{8 Sessions}
    \label{fig:8sessions}
  \end{minipage}
  \vspace{-4mm}
  \caption{Performance under different scheduling policies.}
  \label{fig:design2_ablation}
\end{figure}

We next evaluate the effectiveness of network-aware inference scheduling with all other \sys optimizations disabled. \sys prioritizes sessions in a common space using \textit{Speak} playback slack and \textit{Listen} input staleness. We compare it against three baselines: \textsc{FCFS}, which processes invocations in arrival order; \textsc{Fair}, which reserves half of each maximum batch for \textit{Speak} and half for \textit{Listen}; and \textsc{SH} (\textit{Speak-High}), which always prioritizes \textit{Speak}.
Figure~\ref{fig:design2_ablation} shows that \textsc{Fair} improves over \textsc{FCFS}, while \textsc{SH} achieves the lowest DM but substantially increases TTFR. \sys provides a better balance between the TTFR and DM. \textsc{FCFS} does not account for state-specific urgency, while \textsc{Fair}'s fixed partition cannot adapt to changing demand across states. \textsc{SH} delays input processing even when buffered output permits further generation to wait. \sys exploits this slack to serve stale inputs while protecting imminent playback deadlines.
Specifically, \sys reduces TTFR by up to 7\% and DM by up to 46.7\% relative to \textsc{FCFS}. Compared with \textsc{SH}, it lowers TTFR by 15.0\% while maintaining low DM.

\subsection{Effectiveness of Downlink and Playback}

\begin{figure}[t]
  \centering
  \begin{minipage}[t]{0.49\linewidth}
    \centering
    \includegraphics[width=\linewidth]{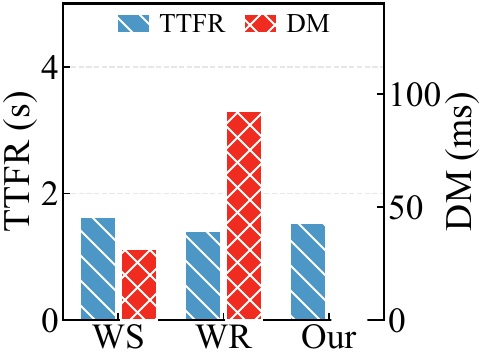}
    \vspace{-6mm}
    \subcaption{$P=3$}
    \label{fig:ablation31}
  \end{minipage}
  \hfill
  \begin{minipage}[t]{0.49\linewidth}
    \centering
    \includegraphics[width=\linewidth]{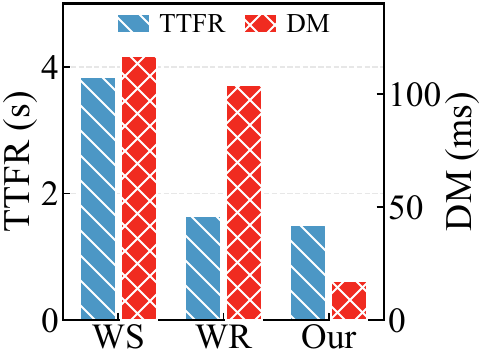}
    \vspace{-6mm}
    \subcaption{$P=6$}
    \label{fig:ablation32}
  \end{minipage}
  \vspace{-4mm}
  \caption{Performance under varying fluctuation frequency.}
  \label{fig:design3_ablation}
\end{figure}

To evaluate downlink delivery and playback under varying network conditions, we vary the frequency of bandwidth changes. For a fair comparison, all systems use the same \emph{WebRTC} uplink, and we vary bandwidth only on the downlink.
We define $P$ as the number of bandwidth switches per minute.
Figure~\ref{fig:design3_ablation} shows the results. Under $P=6$, \emph{WebSocket} incurs the highest TTFR and DM. It lacks application-layer optimizations for media delivery and playback, while TCP's in-order delivery can block subsequent media during loss recovery, delaying response startup and disrupting playback continuity under high-level fluctuations. The \emph{WebRTC} baseline exhibits high DM at both fluctuation levels because it releases generated content along the playback timeline, limiting the amount of future content delivered before bandwidth decreases. \sys maintains low TTFR while substantially reducing DM through coordinated generation-aware early delivery and playback control. 
Specifically, under $P=6$, compared to \emph{WebSocket} and \emph{WebRTC}, \sys reduces TTFR by 60.8\% and 8.6\%, and DM by 85.1\% and 83.3\%, respectively.

\subsection{Generalization of Offline Accuracy Profile}
\begin{figure}[t]
  \centering
  \includegraphics[width=0.4\textwidth]{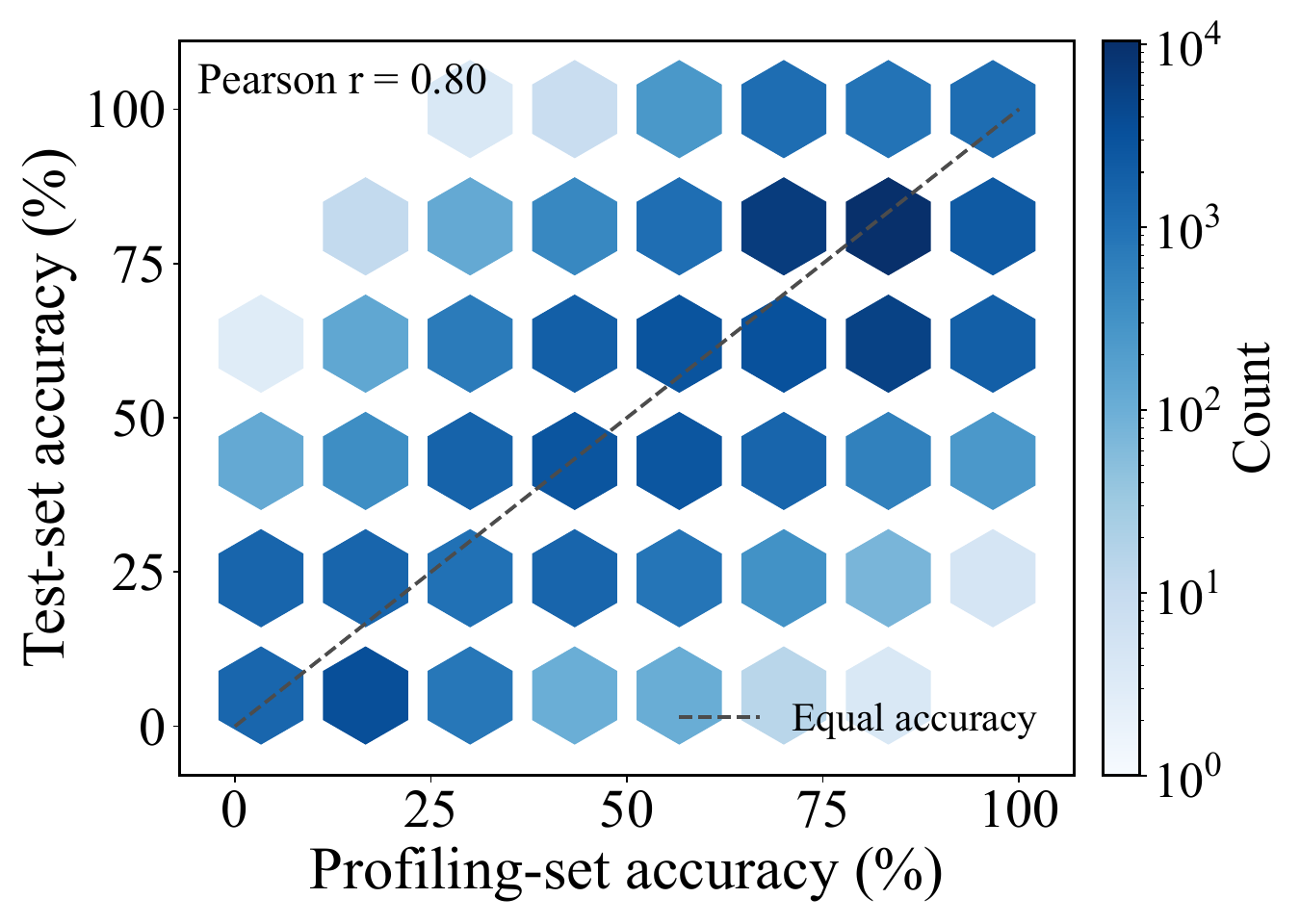}
  \vspace{-4mm}
  \caption{Profiling-test accuracy correlation.}
  \label{fig:profile_split}
\end{figure}

We evaluate whether configuration accuracy measured offline predicts accuracy on unseen media. We randomly divide the dataset into a 60\% profiling set and a 40\% test set, repeating the split 1,000 times. For each split, we construct the profile from the profiling set and compute each configuration's accuracy on the test set.
Figure~\ref{fig:profile_split} compares profiling and test accuracy across all configuration--split pairs. Each bin aggregates pairs with similar accuracy values, with color indicating the count on a logarithmic scale. Darker bins near the diagonal indicate more cases where the same configuration achieves similar accuracy on the profiling and test sets. The pooled Pearson correlation is 0.80, indicating that configurations with higher profiled accuracy tend to achieve higher accuracy on unseen media. These results support reusing the offline profile as a statistical accuracy reference for runtime configuration selection on unseen media.

%% file: tex/7-discussion.tex
\section{Limitations and Future Work}

\noindent\textbf{Model, GPU, and benchmark.}
Our evaluation is constrained by current open-source omni models. The evaluated model supports video input at up to 5 FPS, limiting the configuration space; future models may support higher frame rates and resolutions, increasing communication and inference demands and making adaptive configuration more important. GPU memory also limits colocated sessions, while larger-memory GPUs may support greater concurrency and inference contention, potentially amplifying the benefits of model-backpressure-aware adaptation. Finally, our benchmark contains fewer samples than \textsc{DeviBench}~\cite{wu2026artic} because each trial replays a complete interactive trace in real time, requiring substantially more wall-clock time and GPU occupancy than seconds-long MLLM inference on an uploaded video.

\noindent\textbf{KV Cache optimization for long sessions.}
Long-running full-duplex sessions continuously accumulate conversational context, causing the KV cache to grow over time and eventually become a major memory bottleneck or even lead to GPU out-of-memory failures. An excessively long context may also degrade the model's ability to retain and utilize relevant information effectively. KV-cache offloading, compression, and pruning are therefore complementary optimizations for supporting long-lived sessions and can be integrated independently with \sys to mitigate memory pressure.

\noindent\textbf{Protocols for AI-native RTC.}
\sys builds on \emph{WebRTC} for its mature support for low-latency media delivery, congestion control, synchronization, and loss recovery. However, its abstractions are designed primarily for audio and video playback, while multimodal AI data exhibits heterogeneous deadlines, cross-modal dependencies, and task-dependent importance. 
This motivates exploring a lightweight protocol, potentially built on QUIC~\cite{quic}, that exposes AI-native multimodal delivery semantics directly to the transport layer. 
Such a protocol could jointly determine bandwidth allocation, retransmission, and abandonment according to task semantics, although translating these semantics into efficient transport scheduling remains an open challenge.

\noindent\textbf{Real-world full-duplex interaction: OmniGym.}
Beyond the network and model-serving dynamics studied by \sys, real-world full-duplex interaction is affected by many other sources of uncertainty that can significantly impact QoE. Users may express ambiguous or evolving intent, hesitate or revise their requests, interrupt the model while it is speaking, or provide noisy and incomplete multimodal evidence. These interaction and perceptual distractors can change not only what information the model receives, but also when and how it should respond. As future work, we plan to develop OmniGym, an event-driven runtime framework that uses a user simulator to reproduce adaptive user behaviors and inject controlled interaction, perceptual, and network distractors. OmniGym can provide a reproducible way to evaluate whether full-duplex models remain responsive and successfully complete user tasks under realistic interaction conditions.

\noindent\textbf{Generalizing to other real-time AI media.}
Although \sys targets full-duplex omni-model interaction, its abstraction can be extended to other real-time AI media, including live-stream recommendation, real-time translation, meeting assistants, and interactive avatars. These workloads consume live multimodal streams under task-specific latency, fidelity, and alignment requirements. By expressing such requirements as model-centric specifications, the framework can combine them with network state and inference backpressure to make delivery and scheduling decisions across diverse applications.

%% file: tex/8-relatedwork.tex
\section{Related Works}

\noindent\textbf{Video live streaming.} A large body of work optimizes live-video performance across media processing, network transmission, and delivery infrastructure. Neural-enhancement approaches leverage computation to reconstruct higher-quality video from bandwidth-constrained uplink streams \cite{kim2020neural, yeo2022neuroscaler}. 
Transmission-oriented approaches adapt media encoding and sender behavior to network dynamics \cite{ray2019vantage, tashtarian2024artemis, rtc4, meng2022achieving, meng2023enabling, mowgli-nsdi25, huang2025ace} and improve reliability and robustness through purpose-built mechanisms for loss recovery and multipath transport \cite{rudow2023tambur, meng2024hairpin, dhawaskar2023converge, zhou2024augur, ni2023cellfusion}.
At the service scale, several approaches improve the efficiency and reliability of live-streaming CDNs through infrastructure-wide coordination and observability \cite{li2022livenet, wang2026hcdn, wang2026medley, liu2026horizon}. 
Collectively, these approaches optimize the live-streaming pipeline around network performance, delivery robustness, and human-facing QoE.

\noindent\textbf{AI-native real-time transport.} Recent systems adapt communication to AI workloads by filtering redundant inputs, prioritizing inference-relevant content, progressively transmitting useful information, or replacing raw media with semantic representations~\cite{wu2026artic,limitnet,deepsc,chen2026bits,meng2026sema}. Most closely related to \sys, \textsc{Artic} optimizes video transmission for MLLM assistants through model-aware bitrate adaptation and context-aware encoding, shifting the objective from perceptual quality to model accuracy~\cite{wu2026artic}. However, these approaches treat AI primarily as the endpoint of communication instead of middle point of close loop and rely on request-specific semantic analysis to guide transmission, which incurs additional model inference and limits practical deployment. 

\noindent\textbf{Omni-model serving optimization.}
SGLang-Omni~\cite{sglangomni} and vLLM-Omni~\cite{vllm-omni} are general serving frameworks for omni models that organize heterogeneous components into independently executed stages with stage-level batching and resource management. Recent multimodal serving systems further improve efficiency through component composition and specialized optimizations, including disaggregation, adaptive scaling, modality- and streaming-aware scheduling, GPU sharing, and resource management~\cite{cornserve,mstar,modserve,voxserve,horizonserve,triserve}.
LiveServe further incorporates playback progress and barge-in events into inference scheduling and KV-cache management~\cite{liveserve}. 
However, these systems remain inference-centric and do not jointly control transport, inference, and playback, limiting their ability to handle coupled network and compute dynamics that determine end-to-end interaction quality.

%% file: tex/9-conclusion.tex
\section{Conclusion}

Emerging full-duplex omni-model interaction transforms conventional real-time communication into a closed-loop system in which network transport, model inference, and user playback jointly determine interaction quality. 
This paper argues that lightweight cross-stage signals are sufficient to coordinate these tightly coupled stages and presents \sys, an AI-native real-time communication stack that combines model-aware uplink transport, network-aware inference scheduling, and generation-aware downlink delivery and playback control.
Our results demonstrate that \sys achieves substantial improvements in playback continuity and model accuracy while maintaining low response latency.